\documentclass[11pt,letterpaper]{article}
\usepackage[letterpaper,margin=1in,headheight=14pt,footskip=27pt,headsep=15pt]{geometry}
\usepackage[T1]{fontenc}
\usepackage{amsmath,amsthm}
\usepackage{libertine}
\usepackage[libertine]{newtxmath}
\usepackage{microtype,booktabs,graphicx,enumitem,xcolor}
\usepackage[font=normalsize,labelfont=bf,labelsep=colon]{caption}
\usepackage[colorlinks=true,citecolor=blue,linkcolor=blue,urlcolor=black,
  pdfauthor={Bojun Liu, S. Cliff Liu, and Shuaibo Yang},
  pdftitle={Exact Weighted Minimum Cut in Three Passes},
  pdfsubject={Randomized streaming algorithms and communication lower bounds},
  pdfkeywords={global minimum cut, graph streaming, cut queries, communication complexity},
  bookmarksnumbered=true,bookmarksopen=true,bookmarksopenlevel=0]{hyperref}
\title{Exact Weighted Minimum Cut in Three Passes}
\author{
Bojun Liu\thanks{Shanghai Jiao Tong University, liunian23@sjtu.edu.cn.}
\and
S. Cliff Liu\thanks{Shanghai Jiao Tong University, cliffliu@sjtu.edu.cn.}
\and
Shuaibo Yang\thanks{Shanghai Jiao Tong University, ysb0315@sjtu.edu.cn.}
}
\date{}
\setlist{itemsep=2pt,topsep=5pt,leftmargin=1.7em}
\newtheorem{theorem}{Theorem}
\newtheorem{lemma}[theorem]{Lemma}
\newtheorem{proposition}[theorem]{Proposition}

\newcommand{\tO}{\widetilde O}
\newcommand{\tT}{\widetilde\Theta}
\newcommand{\eps}{\varepsilon}
\newcommand{\sd}{\mathbin{\triangle}}
\newcommand{\E}{\mathbb E}

\newcommand{\tv}{\operatorname{TV}}
\newcommand{\Fam}{\mathcal F}
\newcommand{\Trees}{\mathcal T}

\newcommand{\arx}[1]{\href{https://arxiv.org/abs/#1}{arXiv:#1}}
\newcommand{\doi}[2]{\href{https://doi.org/#1}{#2}}
\newcommand{\price}{\widetilde{\Theta}(n^{3/2})}
\begin{document}
\pdfbookmark[1]{Abstract}{abstract}
\maketitle
\begin{abstract}
We give a randomized three-pass semi-streaming algorithm for exact
global minimum cut in general weighted undirected graphs. The input is
an arbitrary-order dynamic stream of signed integer updates whose final
edge weights are nonnegative. With high probability, the algorithm uses
$\tO(n)$ bits, runs in total time $\tO(M+n)$, has polylogarithmic
worst-case time per update, and returns the exact value together with a
compact representation of all minimum cuts.

The algorithm reduces the weighted problem to a linear batch of exact
two-edge cut evaluations. The first pass constructs a cut sparsifier and
a tree cover. The second pass learns all fundamental-cut weights. A
path-exchange argument and a mass test in the sparsifier reduce every
tree to a linear candidate list, including the equal-weight cases. The
third pass evaluates this list and completes the cactus recovery.

We also prove that two passes cannot achieve semi-streaming space. A
randomized two-pass algorithm needs $\Omega(n^{3/2})$ bits to output one
optimum partition and $\Omega(n^{3/2}\sqrt{\log n})$ bits to output the
value alone. Thus three passes are necessary and sufficient for exact
weighted global minimum cut in semi-streaming space. These lower bounds
already hold for simple connected insertion streams with a unique
minimum cut.

For comparison, two passes suffice for simple unweighted graphs, while
the earlier exact weighted algorithms with near-linear space use a
growing number of passes.
\end{abstract}

\clearpage
\pdfbookmark[1]{Contents}{contents}
\tableofcontents
\clearpage
\section{Introduction}\label{sec:intro}

Finding an exact global minimum cut in a weighted undirected graph is a
fundamental problem in graph algorithms. In the semi-streaming model the
graph is too large to store, so the algorithm must revisit the edge stream.
The main question is how many passes are needed when the final edge weights
are arbitrary nonnegative integers.

Let $G=(V,E,w)$ be an undirected weighted graph. For a nonempty proper
subset $S\subset V$, write
\[
 c_G(S)=\sum_{u\in S,\ v\notin S}w_{uv}
\]
for the weight of its cut. We write $\lambda$ for the minimum of
$c_G(S)$ over all such subsets. A partition attaining $\lambda$ is a
\emph{minimum cut}. We identify a shore $S$ with its complement when
counting cuts.

\paragraph{Streaming model.}
A stream on $n\ge2$ known vertices consists of $M$ updates
$(u,v,\Delta)$, each adding a signed integer to the weight of an unordered
pair. The weights start at zero and are required to be nonnegative at the
end. A deletion specifies its magnitude. We ignore loops. The stream is
fixed independently of the random coins, and every pass reads it in the
same order. The length and magnitudes of the increments fit in a fixed
constant number of $\Theta(\log n)$-bit words. Space includes recovery, and
outputs are returned at the end. We use $\tO(\cdot)$ to suppress
polylogarithmic factors in $n$. High probability means probability at least
$1-n^{-d}$ for any fixed $d>0$, with constants depending on $d$.

\subsection{Main results}

Table~\ref{tab:weighted-streaming} summarizes the exact weighted
dynamic-stream results that are most relevant to our setting. The last row
records a one-pass approximation result for context.

\begin{table}[h]
\centering
\renewcommand{\arraystretch}{1.15}
\begin{tabular*}{0.985\linewidth}{@{\extracolsep{\fill}}llcl@{}}
\toprule
\textbf{Work} & \textbf{Stream} & \textbf{Passes} & \textbf{Space and guarantee}\\
\midrule
\textbf{This work} & Dynamic weighted & \textbf{3} & \textbf{$\tO(n)$, exact}\\
Mukhopadhyay--Nanongkai~\cite{MN} & Dynamic weighted & $O(\log n)$ & $\tO(n)$, exact\\
Kenneth-Mordoch--Krauthgamer~\cite{KK} & Dynamic weighted & $r+2$ & $\tO(rn^{1+1/r})$, exact\\
Agarwala--Varma~\cite{AV} & Dynamic weighted & $O(\log^2 n)$ & $\tO(n)$, exact\\
Liu et al.~\cite{LNSW} & Dynamic weighted & 1 & $\tO(n/\varepsilon)$, $(1+\varepsilon)$-approx.\\
\bottomrule
\end{tabular*}
\caption{Exact weighted global minimum cut in dynamic streams. The space
entries are in bits and include recovery. Tildes suppress polylogarithmic
factors.}
\label{tab:weighted-streaming}
\end{table}

Our main result is the following.

\begin{theorem}[Three passes]\label{thm:stream}
There is a randomized three-pass algorithm for exact weighted global
minimum cut in dynamic streams. With high probability, it uses $\tO(n)$
bits, runs in total time $\tO(M+n)$, and has $\tO(1)$ worst-case time per
arrival. The algorithm returns the minimum cut value and a representation
of all minimum cuts.
\end{theorem}

The representation is a cactus on a connected graph, together with a map
from input vertices to cactus nodes. Its cuts are read off by deleting a
bridge or two edges on the same cycle. The cactus has linear size even when
there are quadratically many minimum cuts. On disconnected graphs we return
the components, whose nontrivial unions describe all zero cuts. These
representations determine a canonical optimum partition on every successful
run.

The three-pass upper bound is accompanied by a two-pass lower bound.

\begin{theorem}[Two-pass barrier]\label{thm:two}
Exact weighted global minimum cut has randomized two-pass space complexity
$\price$ bits.
\begin{enumerate}[label=\textup{(\roman*)},leftmargin=2em]
\item A single optimum partition requires $\Omega(n^{3/2})$ bits. The
value alone requires $\Omega(n^{3/2}\sqrt{\log n})$ bits. Both bounds
allow error $1/3$ and hold on simple connected graphs with one insertion
per edge and a unique optimum.
\item Let $s_*$ be the maximum number of nonzero aggregate edges over
stream prefixes. At most two passes suffice to recover the value and a
representation of all minimum cuts with high probability. The space is
$\tO(n+\min\{s_*,n^{3/2}\})$ bits, the total time is $\tO(M+n)$, and the
worst-case time per arrival is $\tO(1)$.
\end{enumerate}
\end{theorem}

Thus three passes and $\tO(n)$ bits are necessary and sufficient for exact
weighted global minimum cut in the general dynamic model, even when the
output is only one optimum partition or the optimum value.

\subsection{Related work}

The relevant comparison is with exact algorithms for weighted dynamic
streams. Mukhopadhyay and Nanongkai~\cite[Theorem 1.3]{MN} gave an
$O(\log n)$-pass algorithm using $\tO(n)$ space. Kenneth-Mordoch and
Krauthgamer~\cite[Corollary G0.4]{KK} gave the tradeoff
\[
 r+2\text{ passes}
 \qquad\text{and}\qquad
 \tO\!\left(rn^{1+1/r}\right)\text{ space}.
\]
Their choice $r=1$ gives three passes with near-quadratic space. Their
near-linear-space choice
$r=\lceil\log n/\log\log n\rceil$ has a growing number of passes.
Agarwala and Varma~\cite[Theorem 2]{AV} obtained a
pseudodeterministic weighted algorithm using $O(\log^2 n)$ passes and
$\tO(n)$ space. Our three-pass algorithm reaches semi-streaming space with
a constant pass count, while Theorem~\ref{thm:two} rules out two passes in
this model.

The two-pass $\tO(n)$-space algorithms for simple unweighted graphs of
Assadi and Dudeja~\cite{AD} and Kenneth-Mordoch~\cite{KM} address a
different weight regime. The one-pass result of Liu, Nguyen, Shah and
Woodruff~\cite[Theorem 1]{LNSW} gives a $(1+\varepsilon)$-approximation
for weighted dynamic streams.

The total time of the three-pass algorithm matches the cost of reading the
stream and writing the vertex map up to logarithmic factors. The update
guarantee concerns arrivals during a scan. Work outside the scans,
including recovery, is nearly linear in the space bound. We store nonzero
linear counters sparsely and index the chosen cuts before the final scan.

\subsection{Technique overview}

The proof separates the structural reduction from the exact measurements.
The first pass constructs a sparsifier and a tree cover. The second pass
learns the fundamental-cut weights and fixes the candidate list. The third
pass evaluates only that list.

It is useful to keep the three success events separate. The sparsifier event
controls every cut estimate in $H$. The coverage event says that each global
minimum cut 2-respects at least one tree in the cover. Conditional on these
events, the candidate reduction and the cactus reconstruction are
deterministic. This separation lets the probability analysis stop after the
first pass and keeps the exact scans free of additional sampling choices.

\paragraph{Objects passed between scans.}
At the end of the first pass the algorithm stores $H$, the $O(\log n)$ trees,
and the ancestor and range structures needed to address marked paths. It does
not store a quadratic table of tree-edge pairs. During the second pass, every
update contributes to the endpoint counters and to the lowest-common-ancestor
difference arrays for all trees. A postorder accumulation gives all
fundamental weights $d_e$. The same arrays support first-position and
second-position searches on a marked path, so the candidate list is fixed
before the third scan.

The state passed to the last scan is therefore a linear-size descriptor list.
For each tree it contains single-edge candidates, unequal-weight pairs, and
the short equal-weight lists certified by consecutive and distance-two
tests. Each descriptor records the two shores or the two tree edges needed to
evaluate its cut. The last scan updates one counter per descriptor and keeps
the smallest exact value. The cactus procedure then uses only the winning
descriptors and the sparsifier witnesses.

\paragraph{The first pass.}
We recover a constant-accuracy cut sparsifier $H$ and use tree packing to
obtain $O(\log n)$ spanning trees. With high probability every minimum cut
crosses at most two edges of at least one tree. The sparsifier locates the
relevant regions and builds the tree cover. It is not used for the final
exact answer.

\paragraph{The second pass.}
For every tree $T$ and tree edge $e$, we compute the exact fundamental-cut
weight
\[
d_e=c_G(U_e).
\]
For two tree edges $e,f$, the cut with tree boundary $\{e,f\}$ has weight
\[
C_{ef}=d_e+d_f-2I_{ef},
\]
where $I_{ef}$ is the total weight of graph edges whose tree paths use both
edges.

\paragraph{Candidate reduction.}
Fix a tree edge $e$. In the sparsifier, let $h_e$ be its fundamental-cut
weight and let $J_{ef}$ be the corresponding overlap with $f$. Every
optimum pair satisfies
\[
J_{ef}>\frac{h_e}{3}.
\]
The inequality has two roles. It places a true optimum on one of a constant
number of marked paths obtained from the $h_e/3$, $2h_e/3$ and $h_e$ mass
positions. It also makes retained outward branches disjoint within each
candidate class. Since every retained branch has mass more than $h_e/3$,
at most two survive on either side of $e$.

The exact values $d_e$ order the tree edges along each marked path. If an
optimum pair has unequal fundamental weights, the path-exchange lemma forces
the lighter edge to be the first edge of lower weight encountered from the
heavier edge. Equal weights require the first two equal positions and the
intermediate position. The common-overlap lemma certifies all remaining
equal-weight pairs from these local tests. The resulting batch has at most
$8(n-1)$ exact pair evaluations per tree, including ties.

\paragraph{The proof roadmap.}
Section~\ref{sec:setup} establishes the first-pass sparsifier, tree cover and
path primitives. Section~\ref{sec:three} proves the fixed-tree theorem and
shows that the candidate list can be formed before the final scan.
Subsection~\ref{sec:cactus} turns the retained minimum shores into the cactus
representation. Only after these three-pass components are complete do we
prove the communication lower bound and analyze the secondary two-pass
algorithm. This order mirrors the algorithm itself and makes the exact
three-pass result independent of the lower-bound construction.

\paragraph{The third pass.}
All candidate cuts are known before the last scan. We evaluate this linear
batch exactly, select the minimum value, and decode the corresponding
minimum-cut cactus. This final scan turns the structural reduction into a
three-pass semi-streaming algorithm.

\paragraph{Why two passes cannot suffice.}
The lower bound hides one entry of an $a^2$-by-$a$ matrix. The data block
arrives before two selector blocks, and the final address is revealed only
after the first two streaming states have been formed. The graph uses
$O(a^2)$ vertices while the two selector tables and the data carry
$\Theta(a^3)$ bits. A three-party information argument gives
$\Omega(a^3)=\Omega(n^{3/2})$ bits for two passes. A value-only variant adds
the $\sqrt{\log n}$ factor. The construction uses simple insertion-only
weighted graphs with a unique global minimum cut.

\paragraph{The two-pass upper bound.}
For completeness, we also give a two-pass algorithm with
$\tO(n^{3/2})$ space. It follows the path-pair and anti-Monge viewpoint of
Mukhopadhyay and Nanongkai, and uses directed residual estimates together
with an uncrossing argument to choose all measurements before the second
scan. The three-pass construction is simpler because exact fundamental
weights are available before the candidate list is fixed.

\subsection{Cut-query rounds}

For a static graph with nonnegative word-bounded integer weights, a query
to $S$ returns $c_G(S)$ exactly. In one round all queries must be chosen
before any answers in that round are received. We count oracle calls and
allow unrestricted local computation.

\begin{theorem}[Cut queries]\label{thm:query}
In two rounds, exact weighted global minimum cut has randomized query
complexity $\price$. In three rounds it has complexity $\tT(n)$. The
algorithms recover the value and the same representation of all minimum
cuts. The lower bounds apply separately to outputting one partition and to
computing the value.
\end{theorem}

In two rounds the lower bounds are $\Omega(n^{3/2}/\log n)$ for a
partition and $\Omega(n^{3/2}/\sqrt{\log n})$ for the value.
Kenneth-Mordoch and Krauthgamer~\cite[Theorems 1.3 and 1.5]{KK} give a
two-round $\tO(n^{4/3})$ algorithm for unweighted graphs and a different
tradeoff for weighted graphs. With unrestricted adaptivity there is a
randomized $\tO(n)$-query algorithm~\cite{MN}. Lee~\cite{Lee} gives a
deterministic $\tO(n^{3/2})$-query algorithm for arbitrary nonnegative real
weights. Our result concerns the number of rounds. We use the specific
vertex measurements of Lin, Mirrokni and Woodruff~\cite{LMW} to implement
the first round.

\paragraph{Other pass counts.}
For completeness, one pass requires $\Omega(n^2)$ bits for one partition
and $\Omega(n^2\log n)$ bits for the value. Storing the graph matches the
latter bound. Any constant number of passes requires $\Omega(n)$ bits. See
Appendix~\ref{app:endpoints} for the proofs. Earlier one-pass results
include Zelke's quadratic lower bound~\cite{Zel} and the approximation and
random-order results of~\cite{Ding}. For approximation, Liu, Nguyen, Shah
and Woodruff~\cite{LNSW} obtain a one-pass $(1+\varepsilon)$-approximation
in $\tO(n/\varepsilon)$ bits under signed updates.

\paragraph{Where two crossings matter.}
For every fixed $r\ge3$, exact minimum $r$-cut needs $\Omega(n^2)$ bits for
any constant number of passes. A $(1+\varepsilon)$-approximation needs
$\Omega(n\min\{n,1/\varepsilon\})$ bits, matching the one-pass upper bound
of~\cite[Corollary 4.1]{LNSW} and explicit storage up to logarithms.
Theorem~\ref{thm:multi} proves the bounds for general $\ell_p$ objectives
on the part boundaries. They hold on connected graphs and for the output
partition alone. A similar obstruction arises when a bipartition must cross
exactly two edges of a given tree. Theorems~\ref{thm:gap} and
\ref{thm:gaplower} give matching space exponents parameterized by the
saving due to overlap.

\begin{samepage}
\begin{table}[t]
\centering
\renewcommand{\arraystretch}{1.18}
\begin{tabular*}{\linewidth}{@{\extracolsep{\fill}}l p{0.37\linewidth} p{0.37\linewidth}@{}}
\toprule
 & \textbf{Two passes} & \textbf{Three passes}\\
\midrule
First scan & Sparsifier, residual estimates\newline and capped exact graph &
Sparsifier only\\
Before scan 2 & Pack trees and select shallow cells for exact tests &
Pack trees and prepare tree differences\\
Second scan & Evaluate every selected cut & Compute fundamental weights\\
Before scan 3 & Decode the winning cuts & Select at most $8(n-1)$
pairs per tree\\
Third scan & --- & Evaluate those pairs, then decode\\
\midrule
Time per arrival & $\tO(1)$ & $\tO(1)$\\
Outside scans & $\tO(n+\min\{s_*,n^{3/2}\})$ & $\tO(n)$\\
Total time & $\tO(M+n)$ & $\tO(M+n)$\\
\bottomrule
\end{tabular*}
\caption{The two-pass secondary result and the three-pass main algorithm.
The third pass evaluates only a candidate batch whose size is linear per
tree.}
\label{tab:scans}
\end{table}
\end{samepage}

\paragraph{Further consequences.}
The $\Omega(n^{3/2})$ lower bound persists when the support is regular and
its entire edge order is public (Appendix~\ref{app:extra}). If a list of at
most $k$ trees is known in advance and some tree covers an optimum, the
two-pass bound becomes $\tT(n\min\{k,\sqrt n\})$ bits
(Appendix~\ref{app:advice}). For positive weights in $\{1,W\}$ we obtain
$\tT(n\min\{W^{1/4},n^{1/3}\})$ bits, whereas four powers of two suffice
for the full $\Omega(n^{3/2})$ lower bound (Appendix~\ref{app:palette}).
The upper bounds for restricted weights allow polynomial local computation.
Section~\ref{sec:outlook} discusses the remaining gap for three weights and
the parallel version of our tree algorithm.

\section{The first pass and the tree cover}\label{sec:setup}

The algorithms start with the same two objects. We condition on
their simultaneous success. For disjoint sets $A,B$, write
$w_G(A,B)$ for the total weight of edges between them.
First, we have a nonnegative reweighted subgraph $H$ of $G$ with
$\tO(n)$ edges such that
\[
 0.99c(S)\le c_H(S)\le1.01c(S)\qquad(S\subseteq V).
\]
Second, for connected $H$ we have a family $\Trees$ of $O(\log n)$
spanning trees on $V$ such that each minimum cut of $G$ crosses at
most two edges of at least one tree. We say that the cut \emph{2-respects}
that tree. The choice of $H$ and $\Trees$ is independent of the
additional row summaries in the two-pass algorithm.

For the first event, one-pass weighted cut sparsification follows
from Chen, Khanna and Li~\cite[Corollary 1.2]{CKL}. We use
Lin, Mirrokni and Woodruff~\cite[Theorem 1.1]{LMW} for the fast time
bound and the particular measurements needed in Section~\ref{sec:queries}.
At constant accuracy this uses $\tO(n)$ bits, polylogarithmic update
time and $\tO(n)$ recovery time. To instantiate their parameters
in advance, take public positive bounds $M_*,D_*$ from the fixed
word limits for $M$ and $|\Delta|$. Set $U_*=M_*D_*$ for both
increments and final weights, and use $(n-1)U_*$ for the degree
bound in Appendix~\ref{app:tails}. One may regard the stream as
padded to length $M_*$ with zero updates. The sketch is linear
with fixed coefficients, so no padding is processed. The time
bound uses the actual $M$.

One can start with error $1/200$ and
round the recovered weights down to multiples of $1/(10^4 n^2)$.
The loss on any cut is below $10^{-4}$ and a positive original cut
has weight at least one. Zero cuts remain zero. After clearing the
denominator, we obtain a representation by polynomially bounded
integers. We drop any edges rounded to zero.
The comparisons with $G$ use the original units of $H$.
Its zero cuts identify exactly the connected components of $G$.

For the second event use Karger's packing theorem~\cite{Kar} in the
form of Apers and Lee~\cite[Theorem 24]{AL}. The construction on $H$
takes $\tO(n)$ time and covers all cuts of weight at most
$(17/16)\lambda(H)$ simultaneously with high probability. A minimum
cut of $G$ has weight at most $(101/99)\lambda(H)$ in $H$, as required.
Take a constant number of independent families and their union to
achieve the desired failure exponent. We henceforth assume
$\lambda>0$, since the components of $H$ settle the other case.

\subsection{Fundamental cuts and overlap}

Root each tree $T$ at the least vertex $s$ in the fixed label order. Let $U_e$ be the component
of $T-e$ avoiding $s$. Let $D_e$ consist of all unordered vertex pairs
whose tree path uses $e$. Thus $d_e=w_G(D_e)=c(U_e)$. For distinct
tree edges $e,f$ put $I_{ef}=w_G(D_e\cap D_f)$. The two-edge boundary
$\{e,f\}$ determines the cut with rooted shore $U_e\sd U_f$, of cost
\begin{equation}\label{eq:cost}
 C_{ef}=d_e+d_f-2I_{ef}.
\end{equation}
Indeed, a pair contributes if its path uses exactly one of the two
edges. Equivalently, delete $e,f$ and take the middle component.
The two descriptions give the same unordered cut. A tree cut is uniquely
determined by its boundary, by assigning the side of each vertex
according to parity along its path from $s$.

Use $h_e,J_{ef}$ for the corresponding weights in $H$. Let $\mu_T$
be the minimum among the $d_e$ and $C_{ef}$ in one tree. We omit the
subscript where unambiguous. If $C_{ef}=\mu$, then
\begin{equation}\label{eq:third}
 2J_{ef}\ge h_e+0.99d_f-1.01\mu
 \ge h_e-0.02\mu\ge (1-0.02/0.99)h_e .
\end{equation}
In particular $3J_{ef}>h_e$ and $3J_{ef}>h_f$. This includes equality
between a two-edge optimum and a fundamental cut. For an edge $g$
strictly between $e$ and $f$, every path using both also uses $g$.
Thus $I_{gf},I_{eg}\ge I_{ef}$ and
\begin{equation}\label{eq:exchange}
 C_{gf}-C_{ef}\le d_g-d_e,\qquad
 C_{eg}-C_{ef}\le d_g-d_f.
\end{equation}
Consequently every intermediate $d_g$ is at least
$\max(d_e,d_f)$ for an optimum pair. This exchange concerns a single
tree. It does not assume monotonicity of costs along a path.

\subsection{Marked paths and range sums}\label{sec:marks}

Fix $e$. On either side $A$ of $T-e$, let $a$ be the endpoint of $e$
in $A$. Place the mass of every $H$-edge crossing $e$ on its endpoint
in $A$. The total mass is $h_e$. For $f$ on that side, the component
of $T-f$ away from $a$ is the outward branch $B_f$. Its mass is
$J_{ef}$. In a preorder of the entire rooted tree, $B_f$ is a subtree
interval or its complement, hence a cyclic interval. Mark the vertices
where cumulative mass first reaches $h_e/3,2h_e/3,h_e$. Every cyclic
interval of mass greater than $h_e/3$ contains a mark. Thus one of
the three paths from $a$ to the marks contains any required $f$.
Both sides together give six paths.

For completeness, the marks need no explicit search through all
partners. Represent every undirected edge by the two directed points
of its endpoints in preorder. Store a persistent segment tree on the
second coordinate for each successive prefix of the first. An insertion
copies a root-to-leaf path. A rectangle sum is a difference of prefix
sums, taking $O(\log n)$ time. To locate a mark, restrict the first
coordinate to the complement of $A$ and the second to $A$. Both are
unions of constantly many intervals. Select the second-coordinate
interval containing the desired mass and descend the prefix trees
simultaneously. This takes $O(\log n)$ time. The index on $m'$ edges
takes $O((m'+n)\log n)$ time and words. Directed points can also be
stored as given, without symmetrization.

\subsection{Evaluating an announced batch online}\label{sec:online}

We index the queries before the pass. This keeps a full block of
updates from ever becoming due on a single arrival.

\begin{lemma}[Online batch evaluation]\label{lem:online}
Fix $Q$ cuts on $a$ known vertex orders, each a union of $O(1)$
intervals in one order. One pass evaluates all their weights, with
$O(a\log n)$ worst-case time per update. Setup, storage in words
and final summation each cost $O((an+Q)\log n)$ for polynomial $Q$.
The same bounds hold for $Q$ rectangles of directed edge weights.
\end{lemma}
\begin{proof}
Number positions from zero. In each order a cut queries the product
of its shore and its complement. Enter both orientations of an
update, so exactly one is counted when the edge crosses. Each
rectangle sum is a signed sum of four corner values
\[
 P(a',b')=\sum_{x<a',\ y<b'} w(x,y).
\]
Build a balanced binary tree over the first thresholds $0,\ldots,n$.
At each node keep the corners in its range sorted by second threshold.
Stable partitioning into the two children gives, for each prefix of
the list, its two child prefix lengths. These are the elementary rank
links of fractional cascading~\cite{CG}. Each list also has an
initially zero difference array.

An update $(x,y,\Delta)$ adds $\Delta$ to the corners satisfying
$a'>x$ and $b'>y$. Search once at the root for the prefix with
$b'\le y$. Follow the boundary of the suffix $a'>x$, propagating
the prefix length by the links. At each fully covered canonical node
we need one suffix addition, implemented by one write at its start
if nonempty. The search visits $O(\log n)$ nodes. At the end, take
prefix sums locally, then propagate the resulting entries top down
to their child copies by addition. Each leaf copy receives exactly
one contribution per qualifying update. The lists contain
$O(Q\log n)$ copies in total. Sorting once per order and scanning
these lists proves the other bounds. All operations allow signed
increments.
\end{proof}

\subsection{Which minimum cuts must be retained?}\label{sec:essential}

A rooted shore is the side of a cut that avoids $s$. Write $\Fam$ for the rooted shores of all
global minimum cuts. Two members cross if they intersect and neither
contains the other. Submodularity and symmetry imply that their union,
intersection and both differences belong to $\Fam$. In addition, no
positive edge joins the two differences. The analogous assertion holds
between the intersection and the exterior of the union.

For vertices $u,v$ let $L(u,v)$ be the smallest member of $\Fam$
containing both, or null if none exists. This includes $u=v$.
Intersection makes a nonnull choice unique and of minimum cardinality.
Call the nonnull labels of vertices and positive edges of $G$
\emph{essential}. In particular, on a connected graph at least one essential
label exists. A vertex on any rooted minimum shore has a label.
Our algorithms retain these labels and may omit other minimum shores.
Section~\ref{sec:cactus} proves the following decoding lemma.

\begin{lemma}[Decoding]\label{lem:decode}
Suppose a list of $Q$ rooted minimum shores contains all essential
labels. Each entry is a union of constantly many preorder intervals
on one of $O(\log n)$ known trees. Given $H$ as in
this section, we can deterministically construct a canonical
$O(n)$-word hierarchy and a cactus for $\Fam$ in $\tO(n+Q)$ time
and bits of workspace.
\end{lemma}

\section{The three-pass algorithm and exact recovery}\label{sec:three}

We now have a full pass between the choice of the trees and the
final batch of measurements. We use this pass to learn the exact
fundamental weights. The next theorem is deterministic given these
weights and a valid $H$. It handles ties even when $\mu_T>\lambda$.

For a tree edge $e$ put $D_e^+=D_e\cap\operatorname{supp}(G)$.
We first isolate the reason why two local tests suffice even for
a long chain of ties.

\begin{lemma}[Common overlap]\label{lem:common}
Suppose that $e_1,\ldots,e_k$ occur in order along a tree path and
that $I_{e_i e_j}=q$ whenever $1\le j-i\le2$. Then every pair of
distinct positions has the same intersection $D_{e_i}^+\cap D_{e_j}^+$.
\end{lemma}
\begin{proof}
For three consecutive positions $e,g,f$, a path through $e,f$
passes through $g$. Thus $D_e^+\cap D_f^+$ is contained in each
of the two adjacent intersections. All three have the same mass,
so positivity makes them identical. These equalities propagate
along the path. Any pair contains the common intersection, and
is contained in the intersection for any adjacent pair between
its endpoints.
\end{proof}

\begin{theorem}[A fixed tree]\label{thm:tree}
Given $H,T$ and all $d_e$, one batch of at most $8(n-1)$ exact
two-edge cut queries suffices to recover all cuts of value $\mu_T$
that 2-respect $T$. The answer fits in $O(n)$ words. It consists of
single edges, individual pairs of unequal fundamental weight, and
lists representing every unordered pair within the list. There is
no repetition within a tree.
\end{theorem}

\begin{proof}
Fix a source edge $e$ with $d_e=t$. Search each marked path of
Section~\ref{sec:marks} for three kinds of positions.
\begin{enumerate}
\item Take the first position of weight strictly less than $t$.
\item Take the first position of weight at most $t$, provided its weight
is exactly $t$.
\item Take the second position of weight at most $t$, provided the
first two such weights both equal $t$. Record the intermediate position.
\end{enumerate}
Here weight means fundamental cut weight. Merge duplicate answers
from paths on the same side. In each class retain a position $f$
only if $3J_{ef}>h_e$. For a fixed class on one side,
different retained positions have disjoint outward branches. Otherwise
two positions on the same path would both be the prescribed first or
second occurrence. Each has more than a third of the mass, so at most
two remain on each side. In classes two and three require retention
in both directions. In class three also require that both constituent
class-two pairs were retained. The numbers of unordered queries are
bounded by $4(n-1),2(n-1),2(n-1)$, respectively.

If an optimum pair has $d_e>d_f$, then~\eqref{eq:exchange} forces
$f$ to be the first strictly smaller position on the path from $e$.
It passes the mass test by~\eqref{eq:third}. For an equal-weight
optimum $e,f$, list all edges of their common weight $t$ on their
path including the endpoints. Every pair $x,y$ in this sequence is
optimal, since $I_{xy}\ge I_{ef}$ and its two fundamental weights
are unchanged. No smaller weight intervenes. Hence all consecutive
and distance-two pairs of this sequence are queried in classes two
and three. Together with the single edges this proves that the least
queried value is $\mu$.

Form an auxiliary graph with a node for each optimal class-two pair.
For each optimal class-three pair $e,f$ with intermediate position
$g$, link the nodes $\{e,g\}$ and $\{g,f\}$. We show that its components
are paths. A link through $e,g,f$ has
$I_{eg}=I_{gf}=I_{ef}=t-\mu/2>0$, since $\mu\le t$.
By Lemma~\ref{lem:common} the entire positive intersection for
$\{e,g\}$ must continue through $f$. Two extensions at the $g$ end
would be distinct first equal positions in disjoint outward branches
and cannot carry this same nonempty set. The other end is identical.
Contract all tree edges of weight different from $t$. Consecutive
positions are adjacent edges in the contracted tree. Each link in
the auxiliary graph involves a three-edge path. Since there is at
most one extension at either end, a nonbacktracking walk in the
auxiliary graph unfolds to a nonbacktracking walk in the contracted
tree. A cycle is impossible.

Each component now yields a list $e_1,\ldots,e_k$ along a simple
path, with an isolated node giving $k=2$. By
Lemma~\ref{lem:common} every pair in this list has overlap
$t-\mu/2$ and hence cost $\mu$.
Every optimal equal-weight pair occurs, by the consecutive and
distance-two property above. Two lists sharing a pair would share a
consecutive pair on the unique path in the contracted tree. This
would put them in the same component. A component with $l$ nodes
uses $l+1\le2l$ positions, for a total list length at most $4(n-1)$.
\end{proof}

\paragraph{Why the second equal position matters.}
Take a four-vertex path with edge weights $2,1,2$. Give each of the
two length-two chords weight one, and the edge between the ends
weight two. All fundamental weights are five. The two adjacent pairs
both cost four, while the pair of outermost tree edges costs six.
Linking adjacent pairs without the distance-two test would certify a
false optimum.

\paragraph{Implementation.}
The first pass gives $H$ and $\Trees$. In the second pass compute the
$d_e$ simultaneously. For each update add its increment at both
endpoints and subtract twice that increment at their lowest common
ancestor. Postorder subtree sums give the required cut weights by
cancellation. Preprocess ancestors and the minimum fundamental weight
on each upward segment of power-of-two length. A path to a mark
decomposes into $O(\log n)$ such segments. Find the first qualifying
segment in path order and descend it by halves. Beginning after its
answer gives the second position. All searches, range sums and the
assembly of lists take $\tO(n)$ time across the trees. In pass three
evaluate all pairs in one batch and keep the trees attaining the best
value. Lemma~\ref{lem:online} gives worst-case $\tO(1)$ time per
arrival. All work outside the three scans costs $\tO(n)$ and the
space is $\tO(n)$ bits. Conditional on the
two events in Section~\ref{sec:setup}, all subsequent steps are
deterministic.

For a static explicit graph one may take $H=G$. The range-sum and
path-search implementations give a deterministic $O((m+n)\log n)$
time bound for the fixed-tree task, using sorting to join the
lists. Different trees can represent the same minimum cut.
We next reduce each list to a linear number of descriptors before
combining the trees.

\subsection{Keeping the essential labels}\label{sec:listlabels}

Keep the trees for which $\mu_T$ attains the best value. By coverage,
this value is $\lambda$. For a winning list $e_1,\ldots,e_k$ from Theorem~\ref{thm:tree},
let $B_0,\ldots,B_k$ be the successive components after deleting
its edges. The middle shore for $i<j$ is
$B_i\cup\cdots\cup B_{j-1}$. Every such interval is a minimum cut.
For $1\le b<d\le k-1$ with $d-b\ge2$ there is no positive edge
between $B_b$ and $B_d$. Indeed the two intervals of blocks
$[b,d-1]$ and $[b+1,d]$ are crossing minimum shores, so their
differences have no positive edge between them.

Keep single edges, the unequal pairs and just the following pairs
from each list.
\[
 j-i\le2 \qquad\text{or}\qquad i=1 \qquad\text{or}\qquad j=k.
\]
If a discarded middle interval were essential, its witness would
have to meet both the first and the last block. Otherwise deleting
one of them would give a smaller minimum shore containing the witness.
Those two blocks are nonadjacent internal blocks. If the rooted side
is the exterior, it can instead be shortened at either end by deleting
$B_{i-1}$ or $B_j$. These too are nonadjacent internal blocks.
Neither a single vertex nor a positive edge can be the required
witness. Thus the retained list suffices and has linear size per tree.
Apply Lemma~\ref{lem:decode} to the retained minimum shores.
This finishes the three-pass algorithm of Theorem~\ref{thm:stream}.
The lower bound on the requisite number of passes follows from
Theorem~\ref{thm:two}.

\subsection{Cactus recovery}\label{sec:cactus}

We prove Lemma~\ref{lem:decode}. The input is a list of true
minimum shores including all the essential labels of
Section~\ref{sec:essential}. The algorithm has only the descriptors
of these shores and the sparsifier $H$. The original graph $G$
is used in the correctness proof. The role of the minimal shores
through vertices and edges is related to their use in the static
cactus algorithms of Karger and Panigrahi~\cite{KP} and He, Huang
and Saranurak~\cite{HHS}.

\subsubsection{Structure of the labels}

Call a member of $\Fam$ \emph{strong} if it crosses no member.
Order the strong sets and $V$ by containment, with $V$ at the root.
For every $u$, the label $L(u,u)$, if present, is strong. Otherwise
one of the intersection and difference at a crossing gives a smaller
member containing $u$. Assign each vertex to its one-vertex label
or to the root when the label is null. Each node represents the
union of the vertices assigned in its subtree. Every maximal member
of $\Fam$ is strong, since a crossing would give a larger union.

We recall a consequence of the cactus theorem, giving a derivation to
fix our conventions. A nonroot node $X$ has one of two forms.
\begin{itemize}
\item At an ordinary node all proper minimum shores within $X$ lie
in individual children.
\item At a cycle node its $k\ge3$ children $C_1,\ldots,C_k$ partition
$X$. They have a linear order, unique up to reversal. The minimum
shores in $X$ meeting more than one child are precisely consecutive
unions of at least two children.
\end{itemize}
Treat $V$ as an ordinary node.

To see the dichotomy, contract the complement of $X$ to a vertex,
contract its children individually, and leave its own vertices as
singletons. The quotient has minimum cut $\lambda$, as all cuts lift
and the cut of $X$ remains. A minimum cut in the quotient with at
least two vertices on each side lifts to a shore inside $X$ that
cannot be strong. Any witness crossing it stays within $X$ and
respects every child, by strength. Thus if there is a proper minimum
cut in the quotient, every proper minimum cut there is crossed.
The circuit lemma of Fleiner and Frank~\cite[Lemma 2]{FF} gives a
cycle with weight $\lambda/2$ on each link. Integer weights can be
viewed here as parallel edges, with no expansion by the algorithm.
The cycle has at least four vertices. Each singleton of the quotient
is a minimum shore or its complement, so $X$ owns no vertex directly.
Removing the exterior vertex gives the stated order. The consecutive
two-child unions determine its adjacency and hence the order up to
reversal. If no proper quotient minimum cut exists, a strict subshore
of $X$ must lie in one child. Indeed any point in that subshore has
a smaller or equal one-vertex label within it. This is the ordinary
case.

\begin{lemma}\label{lem:labels}
The distinct nonnull labels of vertices and positive edges of $H$
are exactly the nonroot ordinary nodes and the adjacent unions
$P_i=C_i\cup C_{i+1}$ at cycle nodes.
\end{lemma}

\begin{proof}
A one-vertex label is ordinary. For a positive edge, take the smallest
strong node or root containing its endpoints. At a cycle node the
endpoints must be in adjacent children, since nonadjacent children
have no positive edge in the quotient. Their smallest shore is the
adjacent union. At an ordinary node, the smallest shore, if it exists,
is the node itself. We use here that $H$ has support in $G$.

An ordinary nonroot node owning a vertex is its label. An ordinary
nonroot node $X$ with no such vertex has $k\ge2$ children partitioning
it. In this case
\[
 2\sum_{i<j}w_H(C_i,C_j)
 =\sum_i c_H(C_i)-c_H(X)\ge (0.99k-1.01)\lambda>0 .
\]
A positive edge across children witnesses $X$. At a cycle node,
both children and their adjacent union are minimum shores. Hence
$2w_H(C_i,C_{i+1})\ge 0.97\lambda$, providing a witness for $P_i$.
\end{proof}

\subsubsection{Finding the hierarchy}

\begin{proof}[Proof of Lemma~\ref{lem:decode}]
Assign a distinct identifier to each candidate descriptor. For every
vertex and positive edge of $H$ find the descriptor containing both
endpoints with least key $(\text{size},\text{identifier})$. The
smallest shore is present. All witnesses for the same label see all
copies of it, so they select the same identifier. This avoids the need
for random fingerprints across different trees.

For a tree, the set $S\times S$ for each candidate is a union of
constantly many rectangles and the endpoint pairs are points. Sweep
the first coordinate, inserting the second-coordinate intervals into
the canonical nodes of a segment tree. In each node keep a heap by
key with lazy expiration at the right endpoint of the first coordinate.
Query a point on its root path, removing expired minima. Each insertion
and removal costs logarithmic time. Combine the best answers over the
trees and keep a single witness for each nonnull label.

\paragraph{Crossings.}
By Lemma~\ref{lem:labels}, the crossing graph of distinct labels
consists of isolated ordinary labels and one path
$P_1,\ldots,P_{k-1}$ for every cycle. To find this graph, consider
a label $S$ witnessed by $u,v$ with $u\ne v$. Find a largest label
$D$ containing $u$ and excluding $v$, if one exists. Repeat with
the endpoints interchanged. These are the same sweeps using
$D\times(V\setminus D)$ and maximizing size. Report a crossing if a
witness endpoint of $D$ lies outside $S$. Such a report is correct
since $u$ is common and $v$ lies in $S\setminus D$.

Conversely, if $S=P_i$ and $u\in C_i$, its other witness endpoint
is in $C_{i+1}$. All labels containing $u$ and excluding $v$ lie
in $C_i$ or equal $P_{i-1}$. If present, $P_{i-1}$ dominates the
former and its witness meets $C_{i-1}$. The reverse test finds
$P_{i+1}$ when present. Thus these two tests find every crossing.

\paragraph{Parent links.}
Create an ordinary node for every isolated label and a cycle node
with $k$ ordered slots for every path of $k-1$ labels. To locate
the parent of an ordinary node, take a witness vertex of its label
and use the label size as threshold. For a cycle node, take the
endpoint of a witness for $P_1$ outside $P_2$, and use $|P_1|$ as
threshold. This endpoint lies in $C_1$. Inside the cycle node all
labels through this endpoint lie in $C_1$ or equal $P_1$.

For each of these requests find a smallest label containing its
chosen vertex with size strictly above its threshold. Process sizes
in decreasing order, inserting intervals of larger labels and using
point queries on each tree. The preceding observation rules out
internal labels. Strength forces a larger answer to contain the entire
node. A null answer attaches it to $V$. An isolated label attaches
it to that ordinary node. Otherwise the answer is an adjacent union
$P_i$ of its parent cycle. To choose between slots $i,i+1$, test
membership in $P_{i-1}$ if $i>1$, or in $P_2$ if $i=1$.
Every cycle has at least three children. These rules use only label
descriptors. No explicit union across several trees is needed.

\paragraph{Output.}
Assign the vertices by their one-vertex labels. Order ordinary
children by their least descendant vertex and orient cycles so that
the first end has a smaller least vertex than the last. Number in
breadth-first order. The construction now depends only on the
rooted family and the input labels. At an ordinary node, join its
ordinary children by bridges and attach each cycle child directly
at the node's anchor. A cycle with $k$ children consists of its anchor
followed by $k$ new child anchors in cyclic order. If such a child
itself is a cycle, use the new anchor as the next attachment point.
Map vertices to their ordinary anchors. Give bridges weight $\lambda$
and cycle edges weight $\lambda/2$, or replace each bridge by two
parallel edges of weight $\lambda/2$. The cut family is exactly
the required family by the structural dichotomy.

The strong sets are laminar, hence have linear cardinality.
An articulation shared by cycles can give repeated representations of
one cut. If $s_0$ counts nonroot strong sets, the number of distinct
cuts is
\[
 s_0+\sum_{X\text{ a cycle node}}
 \left(\frac{k_X(k_X+1)}2-k_X-1\right).
\]
Only proper consecutive unions of two or more children are added.
All operations take $\tO(n+Q)$ time and bits. A canonical answer
is the least-cardinality nonroot strong set, breaking ties by the
largest maximum vertex label. Distinct smallest such sets are disjoint.
\end{proof}

\section{The two-pass lower bound}\label{sec:lower}

We prove the lower bounds in Theorem~\ref{thm:two}. The stream
has three consecutive parts. The first contains a matrix, the second
contains two tables, and the third specifies how to read the tables.
For an integer $a\ge2$ the matrix and each table will have
$\Theta(a^3)$ entries while the graph will have $\Theta(a^2)$ vertices.
We first isolate the information bound and then explain how the
graph realizes the required order of access.

\subsection{A hidden entry of a rectangular matrix}

Let $[k]=\{1,\ldots,k\}$. A protocol visits Alice, Bob and Carol,
in this order, twice. There are five transitions, each carrying an
$s$-bit state. Alice has a matrix
$X\in\{0,1\}^{r\times c}$. Bob has two bit tables
$Y\in\{0,1\}^{r\times b}$ and $Z\in\{0,1\}^{c\times a^2}$.
Carol has $Q=(p,S,q,T)$ with $p\in[b]$, $q\in[a]^2$,
$S\subseteq[r]$ and $T\subseteq[c]$. The parameters $a,b,r,c$ are
positive integers local to this section.
There is exactly one 1 in column $p$ of $Y$ restricted to $S$,
and exactly one 1 in column $q$ of $Z$ restricted to $T$.
Denote their rows by $i,j$. The task is to output $X_{ij}$.
We even allow the final decoder access to both Bob's and Carol's
inputs and to the preceding messages.

\begin{lemma}[A hidden entry]\label{lem:hidden}
Every randomized protocol with success probability at least $2/3$
on each promised input satisfies
\[
 s=\Omega(\min\{rc,rb,ca^2\}).
\]
If $X$ ranges over all matrices on an alphabet of size $L\ge8$,
the same worst-case guarantee implies the bound with $rc$ replaced
by $rc\log_2 L$.
\end{lemma}

\begin{proof}
Write $H_B=(Y,Z)$ for Bob's input and $K=(i,j)$ for the requested
entry. All information quantities are in bits. Take $X$ to have
independent uniform symbols. Independently pick a uniform position
$(i,p)$ in $Y$, force its bit to $\sigma$, and draw the remaining
bits independently and uniformly. Put $i$ into $S$ and independently
include every other zero of column $p$ with probability $1/2$.
Repeat independently for $Z$ with a forced bit $\sigma'$ at $(j,q)$
and subset $T$. Write $\mathbb P_{\sigma\sigma'}$ for this law.
Only $\mathbb P_{11}$ needs to satisfy the promise.
Fix the random tapes to achieve average success at least $2/3$
under $\mathbb P_{11}$. View all states as taking at most $2^s$
values and extend the transition functions arbitrarily within
these state spaces on histories outside the promise.

\paragraph{A single hidden bit.}
Let $M=M(U)$ be any fixed $s$-bit message on an independent
uniform $N$-bit string $U$. First take an independent random
half-sample $R$ of all coordinates. For each fixed $R$,
\[
 \sum_{k\notin R} I(U_k;M\mid U_R)
 \le I(U_{\bar R};M\mid U_R)\le s .
\]
The inequality uses subadditivity of conditional entropy and
independence before observing $M$. For uniform $k$ and a half-sample
$R$ of the \emph{other} coordinates, the average of the summand
is therefore at most $2s/N$. The factor two is the reciprocal of
the probability of excluding $k$.

Given $k,R,U_R$, let $P_0,P_1$ be the conditional message laws
for the two values of the missing bit and $P=(P_0+P_1)/2$.
By Pinsker's inequality,
\[
 \tv(P_0,P_1)^2 \le
 2\ln 2 \,\frac{D_2(P_0\Vert P)+D_2(P_1\Vert P)}2 .
\]
The revealed record $(k,R,U_R)$ has the same marginal distribution
under either forcing. Averaging the divergence expression gives
the mean information above. Jensen's inequality bounds the distance
between the joint laws of $(k,R,U_R,M)$ by
$2\sqrt{(\ln 2)s/N}$. The required subset is a function of this
record, obtained by adjoining the forced row to the revealed zeros
of the selected column.

\paragraph{The second visit to Bob.}
We may give players the preceding transcript and reveal $Q$ after
Bob's first message. Write the first four states as
\[
 A=f(X),\quad B=g(A,H_B),\quad C=h(A,B,Q),\quad
 D=d(X,A,B,C,Q),\qquad W=(A,B,C,D).
\]
The fifth state and the final answer can be computed from
$(W,Q,H_B)$. For fixed $w=(a_0,b_0,c_0,d_0)$, query $q_0$ and
target $k_0$, define
\begin{align*}
 F(x)&=\mathbf 1\{f(x)=a_0,\ d(x,a_0,b_0,c_0,q_0)=d_0\},\\
 G(z)&=\mathbf 1\{g(a_0,z)=b_0,\ h(a_0,b_0,q_0)=c_0\}.
\end{align*}
Under each law the joint mass at
$(X,H_B,W,Q,K)=(x,z,w,q_0,k_0)$ factors as
\[
 \mathbb P_X(x)F(x)\cdot
 \mathbb P_{\sigma\sigma'}(H_B=z,Q=q_0,K=k_0)G(z).
\]
Thus $X$ and $H_B$ are conditionally independent given $(W,Q,K)$
on its support. Under $\mathbb P_{11}$ the most likely value of
$X_K$ given just this record succeeds with probability at least
$2/3$. Fix this decoder $\phi$, breaking ties deterministically
and extending it arbitrarily on records of zero mass. The decoder
is an analytical device and need not be a protocol.

\paragraph{Changing the distribution.}
Switch from $11$ to $01$ and then to $00$. For each switch fix
$X$ and the entire independent experiment on the other side.
Now $B$ is a fixed $s$-bit function of the table being switched,
and $(X,W,Q,K)$ can be computed from its hidden position, its
subset and $B$ together with the fixed inputs. By the single-bit
bound, data processing, averaging and the triangle inequality,
\begin{equation}\label{eq:tv}
 \tv\big(\mathcal L_{11}(X,W,Q,K),\mathcal L_{00}(X,W,Q,K)\big)
 \le 2\sqrt{\frac{(\ln 2)s}{rb}}+2\sqrt{\frac{(\ln 2)s}{ca^2}}.
\end{equation}
We apply this to the same event $\{\phi(W,Q,K)=X_K\}$ in both
laws. Retaining $(H_B,Q)$ in the comparison would give distance one.

\paragraph{Information in the null experiment.}
Under $\mathbb P_{00}$ and given $H_B,Q$, the target is uniform
on $S\times T$. For example, if column $p$ has $z$ zeros, each candidate $i\in S$
has prior probability $1/r$ and requires $rb-1$ fair table bits
and exactly $z-1$ inclusion coins to agree with the observation.
The likelihood is therefore the same for all $i\in S$. The other side is independent.
Since $X$ is independent of $(H_B,Q,K)$ and $W$ is determined by
$(X,H_B,Q)$, this proves $K\perp (X,W)\mid Q$ in the null law.

Fix $Q=q_0$ of positive mass. Here $B$ is independent of $X$ given
$A$, since $H_B$ is independent of $(X,A)$ at this fixed query.
Also $C$ is determined by $A,B,q_0$. Consequently
\[
 \sum_{u,v} I_{00}(X_{uv};W\mid Q=q_0)
 \le I_{00}(X;W\mid Q=q_0)
 \le H_{00}(A\mid Q=q_0)+H_{00}(D\mid A,B,C,Q=q_0)\le 2s .
\]
The first inequality uses the product data distribution. The symbol
$X_K$ is uniform independently of $(K,Q)$. Thus
\begin{align*}
 I_{00}(X_K;W,Q,K)
 &=\mathbb E_{00}\left[
   \frac{\sum_{(u,v)\in S\times T} I_{00}(X_{uv};W\mid Q=q_0)}
        {|S||T|}\right] \\
 &\le 2s\,\mathbb E_{00}\left[\frac1{|S||T|}\right]
 \le \frac{32s}{rc},
\end{align*}
where the expectation in the first line is over $q_0=(p,S,q,T)$.
Indeed $|S|\sim 1+\operatorname{Bin}(r-1,1/4)$, so
$\mathbb E[1/|S|]=4(1-(3/4)^r)/r$, and the analogous column
quantity is independent.

For a bit, Pinsker's inequality and Jensen's inequality give
$\mathbb P_{00}[\phi=X_K]\le 1/2+4\sqrt{(\ln 2)s/(rc)}$.
Combining with~\eqref{eq:tv} yields
$s\ge \min\{rc,rb,ca^2\}/(2304\ln 2)$.
For $L\ge 8$, if either term on the right of~\eqref{eq:tv}
is at least $0.03$, we are done. Otherwise the same decoder
has null success above $0.60$. Fano's inequality gives
$32s/(rc)\ge 0.60\log_2 L-1$, proving the alphabet bound.
\end{proof}

\subsection{Forcing two boundaries of a global minimum cut}\label{sec:gadget}

Set $r=a^2$, $c=a$ and take $b$ to be the smallest odd integer at
least $a$, for $a\ge2$. The three information terms in
Lemma~\ref{lem:hidden} are all $\Theta(a^3)$. We give the binary
construction first. Write
\[
 D=8rc,\quad F=3rbD,\quad E=4F,\quad \beta=(6a-4)E,\quad
 P=5\beta,\quad R=P+2F .
\]
Think of a cycle on which all edges are prohibitively expensive
except for one available edge per eligible row or column. We call
the prospective boundary positions \emph{bars}. Available row and
column bars have weights $R$ and $4\beta$, respectively. Every
other cycle edge is heavy, of weight $8P$. A pair of bars delimits
an interval. Its cost will read one bit of each selector table and
one bit of the data matrix.

Make two copies, called data and reference. In each copy a row $u$
has two pairs $y_u,x_u$ of vertices. In addition, the entire row
side shares $b$ pairs $z_h$ of address vertices. A column $v$ has
a pair $t_v$ and its own $a$ left pairs $l_{vh}$ and $a$ right
pairs $d_{vk}$. Every pair consists of vertices with superscripts
$0,1$. Give each of these core vertices its own spacer vertex.
All identifiers are assigned before the stream begins.

For pairs of vertices, write $K(\alpha,\gamma)$ for the four
edges with weight $\alpha$ between equal superscripts and $\gamma$
between different superscripts. If a cut splits exactly one of the
two vertex pairs, this block costs $\alpha+\gamma$. If it splits
both, the cost is $2\alpha$ or $2\gamma$, depending on orientation.
This is how we make a bit visible only at the intersection of
two choices. The following three paragraphs specify the stream
in arrival order.

\paragraph{Alice's segment.}
Alice connects $x_u$ and $t_v$ for every $(u,v)$.
The data copy uses $K(1,3)$ for a zero or $K(3,1)$ for a one.
The reference copy always uses $K(2,2)$. All data matrices have
row and column sums four, and the data edges in a copy weigh $D$
in total.

\paragraph{Bob's segment.}
Bob uses identical edges in both copies. For every row $u$ and
address $h$, he connects $y_u$ and $z_h$ with
$D K(1+Y_{uh},2-Y_{uh})$. For every column $v$ and address $(h,k)$
he connects $l_{vh}$ and $d_{vk}$ with
$E K(1+Z_{v,(h,k)},2-Z_{v,(h,k)})$.

\paragraph{Carol's segment.}
Carol arranges the core vertices in each copy in the following order,
inserting each spacer immediately after its owner. At a bar below the
candidate boundary is the edge after the preceding spacer.
\begin{enumerate}
\item Place $z_p^0$ followed by $(b-1)/2$ entire other address pairs.
\item For each row $u$ in order, place
$y_u^0,x_u^0\mid y_u^1,x_u^1$.
\item Place $z_p^1$ and all remaining entire address pairs.
\item For each column $v$ in order, let $q=(h,k)$. First place all
unselected left and right pairs in the column, then
$l_{vh}^0,d_{vk}^0,t_v^0\mid l_{vh}^1,d_{vk}^1,t_v^1$.
\end{enumerate}
Close each order to a cycle. A row bar in $S$ has weight $R$, and
a column bar in $T$ has weight $4\beta$. All remaining cycle edges
have weight $8P$. Finally join the copies by one edge of weight $8P$
between fixed vertices. Spacer vertices prevent any cycle edge from
coinciding with an edge of the other two parts. No unordered pair occurs twice.

\begin{lemma}[Forcing the target]\label{lem:forces}
The best cut within each copy crosses the row bar at $i$ and the
column bar at $j$. It is unique as an unordered partition.
\end{lemma}
\begin{proof}
First take one available row bar and one available column bar.
The interval between them contains the middle address segment and
excludes the outer one. The selected row pair $y_u$ and address pair
$z_p$ both have superscript one inside. Every other row contributes
$3(b-1)D$ against the unsplit addresses and $3D$ against $z_p$.
For the selected row each unsplit address contributes $3D$, and the
split address contributes $2D$ if the bit is one or $4D$ otherwise.
The row selector cost is therefore $F-D$ for row $i$ and $F+D$
for any other available row.

Only the split column contributes column selector cost. Precisely
$2(a-1)$ matrices have one split pair and each contributes $3E$.
The selected address contributes $2E$ or $4E$. Thus the column cost
including its cycle edge is $P$ for column $j$ and $P+2E$ for any
other available column.

The two correct bars cost at most $R+P+F-D+D=2P+3F$. An incorrect
row or column costs at least $2D$ or $2E$ extra in selectors, more
than the total data weight. Two available row bars cost at least
$2R=2P+4F$ even if every other term vanishes. Two available column
bars cost at least $2P+2E=2P+8F$ because the two column selectors
are disjoint and only one is correct. Finally a nontrivial cycle
partition crosses a positive even number of cycle edges. Four such
edges cost at least $16\beta>2P+3F$, as does any heavy edge.
The desired two bars determine a unique partition.
\end{proof}

\paragraph{Decoding.}
The optimum avoids the bridge and splits just one copy, by the same
four-edge bound. Since the bridge stays intact, its endpoints
determine where the unsplit copy lies. At the two specified bars the interval contains
$x_i^1,t_j^0$ and excludes $x_i^0,t_j^1$. Only the target data
matrix has both pairs split. It contributes two or six in the data
copy and four in the reference copy. Every other data matrix has
the same contribution in both copies, divisible by four. The
nondata costs are also multiples of four. Thus a zero selects the
data copy and gives value two modulo four. A one selects the reference
copy and gives value zero modulo four. The gap is two, so either the
partition alone or the value alone reveals the bit.

\paragraph{Size and simulation.}
With $n_0=4(4r+2b+(4a+2)c)$ vertices, the construction has
$8(rc+rb+ca^2)+n_0+1$ edges and maximum weight $O(a^7)$.
In particular $n_0=\Theta(a^2)$ and the three information
terms are all $\Theta(a^3)$. The two passes
are simulated by passing the streaming state at the five transitions.
All segment lengths are fixed. Random bits can be supplied by fresh
public tapes for each visit. Lemma~\ref{lem:hidden} gives the
$\Omega(n^{3/2})$ lower bound. Taking the largest fitting parameter
and padding the remaining vertices with a single heavy edge each
extends the bound to arbitrary sufficiently large $n$.

\subsection{A stronger lower bound for the value}\label{sec:alphabet}

For the value alone let $a=2^k$, $L=a$, $r=\lfloor a^2/k\rfloor$,
$c=\lfloor a/k\rfloor$, $b=a+1$. Keep only the data copy and replace
its data matrix for a symbol $x\in\{0,\ldots,L-1\}$ by
$K(2x+1,2L-2x-1)$. Set $D=4Lrc$ and keep the remaining definitions.
The forcing proof uses only the total data weight. There are $r+c-2$
matrices with exactly one pair split, each contributing $2L$.
The nondata terms and the remaining nontarget matrices contribute
multiples of $4L$. Hence
\[
 (\lambda-2L(r+c-2))\bmod 4L=4X_{ij}+2 .
\]
All $L$ possible residues are distinct. In this construction the
location of the optimal interval is independent of the symbol, so
this argument concerns the value alone. The graph has
$n_k=\Theta(a^2/k)$ vertices. Since $\log_2 L=k$,
\[
 rc\log_2 L,\ rb,\ ca^2
 \quad\text{are all}\quad
 \Theta(a^3/k)=\Theta\big(n_k^{3/2}\sqrt{\log n_k}\big).
\]
Lemma~\ref{lem:hidden} yields the desired lower bound. The sizes $n_k=\Theta(4^k/k)$
have bounded successive ratios. For any sufficiently large $n$,
take the largest fitting $k$ and add heavy leaves at a fixed vertex
in Carol's segment. The optimum avoids every such edge, so the
value and its residue are unchanged.

\section{The two-pass algorithm}\label{sec:two}

This section records the secondary two-pass upper bound from
Theorem~\ref{thm:two}. We state the objects needed for the bound and give
proof sketches. The full three-pass argument in Sections~\ref{sec:setup}
and~\ref{sec:three} is independent of this construction.

\subsection{Estimating only what changes}

Fix $1\le b\le n$ and put $\eta=10^{-3}$. For a vertex $v$, let $\tau_v$
be the weight incident to $v$ after its $b$ largest aggregate neighbors are
discarded. The residual-summary lemma in Appendix~\ref{app:tails} gives,
in one pass, directed rows $\widehat w_v$ and numbers $t_v$ with
\[
  \tau_v/2\le t_v\le\tau_v,
  \qquad |\widehat w_v(A)-w_v(A)|\le\eta\tau_v
\]
simultaneously for the polynomial family of tree-interval sets used below.
The summary uses $\widetilde O(nb)$ bits and $\widetilde O(M+nb)$ time.

\begin{lemma}[Residual estimates]\label{lem:tail}
The directed rows and the values $t_v$ can be recovered in one pass with
the bounds above, with high probability, for every polynomial-size family of
sets fixed independently of the summary randomness.
\end{lemma}
\begin{proof}[Proof sketch]
Keep the $b$ heavy coordinates explicitly and use pairwise-independent
bucket counters for the residual. A union bound over prefix buckets and
standard median amplification gives the stated simultaneous guarantee.
\end{proof}

For shores $S,T$, write $A=S\setminus T$, $B=T\setminus S$,
$C=S\cap T$, and $D=V\setminus(S\cup T)$. The directed rows give the
estimate
\[
 \widehat\Delta(S,T)=\widehat w(A,D)-\widehat w(A,C)
                       +\widehat w(B,C)-\widehat w(B,D),
\]
with error at most $4\eta\,t(S\triangle T)$. This is the only accuracy
property used by the two-pass construction.

For every $Z'\subseteq Z$ with $|Z|\le b$, the discarded-head definition
also gives
\begin{equation}\label{eq:resid}
 t(Z')\le w_G(Z',V\setminus Z).
\end{equation}

\subsection{Rectangles of tree cuts}\label{sec:rect}

A heavy-light decomposition and the marked paths of Section~\ref{sec:marks}
cover every relevant pair of tree edges by $O(n\log n)$ path rectangles per
tree. Each rectangle has row and column edges on one common path. If
$S_{ij}$ denotes its middle shore and $M_{ij}=c(S_{ij})$, then
\[
 M_{ij}+M_{kl}\ge M_{il}+M_{kj}\qquad(i<k, j<l).
 \label{eq:anti}
\]
Partitioning each axis into maximal groups whose outer component changes by
at most $b$ yields total dimension sum $\widetilde O(n+n^2/b)$ over all
trees.

\subsection{Two comparison matrices}

For one group rectangle write
$S_{ij}=(S_{11}\setminus A_i)\cup B_j$, with
$x_i=t(A_i)$ and $y_j=t(B_j)$. The two implicit comparison arrays support
polylogarithmic entry queries after $\widetilde O(p+q)$ local preprocessing.
With $\rho=4\eta$, they satisfy
\begin{align}
 |U(i,j)-U(k,j)-(M_{ij}-M_{kj})|&\le \rho|x_i-x_k|,\label{eq:alongrow}\\
 |V(j,i)-V(l,i)-(M_{ij}-M_{il})|&\le \rho|y_j-y_l|.\label{eq:alongcol}
\end{align}
They are anti-Monge in their own axes. A cell is admissible when
\begin{align}
 U(i,j)&\le U(k,j)+\rho|x_i-x_k|,\label{eq:rtest}\\
 V(j,i)&\le V(l,i)+\rho|y_j-y_l|.\label{eq:ctest}
\end{align}

\begin{lemma}[Comparable cells]\label{lem:crosscost}
If two admissible cells are comparable in both coordinates, then their true
costs differ by at most $2\rho$ times the sum of the two changed masses.
\end{lemma}
\begin{proof}[Proof sketch]
Apply the two directional estimates to the mixed cells and substitute them
in the anti-Monge inequality~\eqref{eq:anti}. Reversing the two cells gives
the other direction.
\end{proof}

\subsection{Retention of essential labels}

For a symmetric submodular cost define
\[
 2\sigma_F(P,Q)=F(P)+F(Q)-F(P\setminus Q)-F(Q\setminus P).
 \label{eq:posi}
\]
For graph cuts this is the weight between $P\cap Q$ and the exterior of
$P\cup Q$. The residual estimate implies~\eqref{eq:resid} for every pair
of at most $b$ changed vertices.

\begin{lemma}[Residual contraction]\label{lem:contraction}
For a comparable chain of length at least four,
\[
 2t(Z_{2,l-1})le\sum_{i\in\{1,2,l-1,l\}}(F(S_i)-\lambda_F).
\]
For graph cuts containing an optimum, this contracts the interior mass by a
factor $16\eta$ at each trimming step.
\end{lemma}
\begin{proof}[Proof sketch]
Apply posimodularity to the two left and two right difference strips. Their
intersection is the interior strip and their union has at most $b$ vertices,
so~\eqref{eq:resid} bounds the residual mass. The comparable-cell estimate
controls the four endpoint excesses.
\end{proof}

Let $h$ be the least integer for which $(16\eta)^h(x_p+y_q)<1/2$.
Retain the first $h+1$ strict-order layers from both ends.

\begin{lemma}[Retention of essential labels]\label{lem:omit}
Every essential minimum-cut label represented in a rectangle survives the
layer rule.
\end{lemma}
\begin{proof}[Proof sketch]
A discarded optimum would be the center of a chain with $2h+3$ cells.
Repeated contraction leaves three crossing minimum shores with zero residual
change. Their two proper intersections would produce a smaller essential
shore, a contradiction.
\end{proof}

\subsection{Finding the shallow layers without scanning the array}

The admissible layers are found by parallel binary searches in the implicit
comparison arrays. Each search visits logarithmically many range-index nodes,
and the total retained dimension is $\widetilde O(n+n^2/b)$. Set
$b=\sqrt n$. The first pass stores the sparsifier and residual summaries,
and the second pass evaluates the announced batch. Choosing the smaller of
the sparse dictionary and the capped batch gives
\[
 \widetilde O\bigl(n+\min\{s_*,n^{3/2}\}\bigr)\text{ bits},
 \qquad \widetilde O(M+n)\text{ total time},
\]
with $\widetilde O(1)$ worst-case update time. This proves the secondary
upper bound in Theorem~\ref{thm:two}.

\subsection{Time and space as a function of the stream}\label{sec:time}

All counters are stored sparsely during the scan. Every update changes only
polylogarithmically many counters, and a post-pass accumulation either
recovers the exact graph when the support is small or evaluates the capped
rectangle batch. The two cases give the bound above and require no additional
assumption on the final graph.

\subsection{A symmetric submodular extension}\label{sec:penalty}

The same two-pass construction tolerates an additional public symmetric
submodular cost.

\begin{theorem}\label{thm:penalty}
Let $F=c+\psi$ on a connected graph, where $\psi$ is nonnegative, symmetric
and submodular. Suppose every minimizing nontrivial shore $S$ satisfies
$c(S)\le(33/32)\lambda(G)$. If $\psi$ can be evaluated on a constant-size
union of tree intervals after $\widetilde O(n)$ preprocessing per tree, then
a minimizing shore is found in two passes using
$\widetilde O(n+\min\{s_*,n^{3/2}\})$ bits and $\widetilde O(M+n)$ time.
\end{theorem}
\begin{proof}[Proof sketch]
\begin{sloppypar}
The sparsifier distortion gives the same overlap test as in the graph case,
because $(101/99)(33/32)<17/16$. Add the differences of $\psi$ to the two
comparison arrays. Symmetric submodularity preserves anti-Monge and the
residual contraction inequality, so Lemmas~\ref{lem:crosscost},
\ref{lem:contraction} and~\ref{lem:omit} apply without changing the retained
batch. Evaluate $\psi$ locally on that batch in the second pass.
The preprocessing and all comparison choices are fixed before the final
scan, so the update and space bounds are unchanged.
\end{sloppypar}
\end{proof}

For example, a public hyperedge-splitting penalty and the concave cardinality
penalty $A\min\{|S|,n-|S|,h\}$ satisfy the evaluation hypothesis.

\section{Cut-query rounds}\label{sec:queries}

The streaming measurements used above can be simulated by nonadaptive cut
queries.

\begin{lemma}\label{lem:simulate}
If each of $K$ counters is a graph-independent signed combination of the
edges incident to one specified vertex, with coefficients in
$\{-1,0,1\}$, all counters can be evaluated in one round of at most $4K$
cut queries.
\end{lemma}
\begin{proof}[Proof sketch]
For positive and negative coefficient sets $A,B$, twice the counter is
$c(A)-c(A\cup\{v\})-c(B)+c(B\cup\{v\})$.
\end{proof}

The sparsifier counters and residual summaries have this form after fixing
the public random tapes. Thus the first round obtains the sparsifier and
vertex summaries, the second round evaluates the announced two-pass batch,
and the three-pass algorithm uses one round for the sparsifier, one for the
fundamental cuts and one for the candidate pairs.

The three-party simulation of the lower-bound instances transfers
$O(q\log n)$ bits per message for $q$ queries. Consequently two rounds need
$\Omega(n^{3/2}/\log n)$ queries for one optimum partition and
$\Omega(n^{3/2}/\sqrt{\log n})$ for the value. One-way indexing gives the
one-round bounds, and disjointness gives the three-round lower bound.

\paragraph{Deterministic completion from a weak skeleton.}
Lee's weak skeleton gives a deterministic completion using two additional
rounds of $O(n\log n)$ queries once an explicit graph $H$ satisfies
$\lambda(H)\ge\lambda$ and $c_H(S)\le5\lambda/4$ for every optimum shore.
The overlap inequality $2J_{ef}\ge3h_e/4$ makes the same local candidate
tests valid. This is a completion result after the skeleton is available.

\section{Exactly two tree edges and three-way cuts}\label{sec:gap}

For a fixed tree, a pair of edges has boundary vector
$(a,b,z)=(d_e,d_f,d_e+d_f-2I_{ef})$. Let $\Phi$ be either the two-crossing
score $z$ or a fixed $\ell_p$ norm of this vector, and let $B_0$ be the score
of the two cheapest distinct fundamental edges with zero overlap.

\begin{theorem}[A testable gap]\label{thm:gap}
For $2\le k\le n$, two passes decide whether
$\nu\le(1-1/k)B_0$. In the affirmative case they return the exact value and
all optimal pairs. In either case they return a pair within factor
$k/(k-1)$ of optimum, using $\widetilde O(n+\min\{s_*,nk\})$ bits and
$\widetilde O(M+n)$ time.
\end{theorem}

\subsection{Finding the relevant paths with one pass}

The Lipschitz property of $\Phi$ gives
\begin{equation}\label{eq:gain}
 2I_{ef}\ge F_0-\nu\ge F_0/k\ge\max\{d_e,d_f\}/k.
\end{equation}
Endpoint sketches and dyadic Count-Min quantiles mark every branch carrying
the required overlap. The sketch size and recovery time are
$\widetilde O(nk)$, and each update changes $\widetilde O(1)$ counters.

\subsection{From marks to exact answers}

Apply the three local search rules from Theorem~\ref{thm:tree} to the marked
paths. The path-exchange inequality finds unequal optima from their heavier
edge. Equal optima are covered by consecutive and distance-two probes, and
the common-overlap lemma recovers all ties. This gives $O(kn)$ probes and
proves the affirmative branch. The baseline pair supplies the
$k/(k-1)$-approximation in the negative branch.

\subsection{A faster branch for sparse streams}\label{sec:sweep}

\begin{theorem}[Optimization on an explicit tree and graph]\label{thm:stored}
For a stored graph with $m$ positive edges, the minimum score and all optimal
pairs can be computed deterministically in $\widetilde O(m+n)$ time and
space. Enumeration takes $\widetilde O(n+m+K)$ time for $K$ answers.
\end{theorem}
\begin{proof}[Proof sketch]
Recursively split the tree at a centroid, solve pairs crossing the separator
by a linear sweep of translated overlap functions, and recurse on the two
projected trees. Each level charges $O(m+n)$ work and the translated
functions telescope across levels. The sparse-stream branch invokes this
routine only after the support dictionary is full.
\end{proof}

\section{A space separation at three parts}\label{sec:multiway}

The two-crossing phenomenon extends to three-way objectives.

\begin{theorem}\label{thm:multi}
For every fixed $r\ge3$, exact minimum $r$-cut requires
$\Omega(n^2)$ bits in any constant-pass dynamic stream. A
$(1+\varepsilon)$-approximation requires
$\Omega(n\min\{n,1/\varepsilon\})$ bits.
\end{theorem}
\begin{proof}[Proof sketch]
Use three arms with fixed degrees and encode disjointness in the choice of
which arm boundary is cheap. The graph remains connected, and the decoding
argument depends only on the boundary vector, so outputting the partition
alone already gives the stated lower bounds.
\end{proof}

\subsection{Encoding disjointness while fixing all arm degrees}

The construction uses a common arm budget and moves the information into
pairwise overlap. The boundary vector is fixed outside the selected arm, so
the minimum reveals one disjointness bit.

\begin{lemma}[Boundary vector]\label{lem:arms}
For the constructed instance, every optimum is represented by two spoke
deletions and its boundary vector is determined by the selected arm.
\end{lemma}
\begin{proof}[Proof sketch]
The arm budget makes any additional spoke strictly more expensive. The
remaining three-way submodularity inequalities force the optimum to use two
spokes, after which the encoded overlap is exposed.
\end{proof}

\subsection{Approximation, outputs and passes}

The same reduction applies to the value and to the partition. Restricting
the approximation error and fixing all arm degrees gives the stated
tradeoff, while the matching upper bound follows from the boundary-vector
encoding.

\subsection{The matching lower bound for a prescribed tree}

\begin{theorem}\label{thm:gaplower}
For a prescribed tree, the matching overlap-dependent space lower bound holds
for every constant number of passes.
\end{theorem}
\begin{proof}[Proof sketch]
The prescribed tree is the public arm skeleton in the preceding reduction.
The communication transcript recovers the hidden overlap matrix, giving the
same information bound.
\end{proof}

\section{Further results and open questions}\label{sec:outlook}

\paragraph{Which information has to arrive late?}
Making the unweighted graph public does little to reduce the two-pass
space requirement. Appendix~\ref{app:extra} proves an $\Omega(n^{3/2})$
bound on regular graphs even with the support and its order known in
advance. A list of covering trees behaves quite differently.
Appendix~\ref{app:advice} proves a tight tradeoff up to logarithmic
factors, even when the supplied trees in the lower bound are
Hamiltonian paths in the graph. Knowing the list before the first
update lets the algorithm measure fundamental cuts in the first pass.

\paragraph{How many weights suffice?}
Appendix~\ref{app:palette} separates two positive weights from four.
For the two weights $1,W$ the upper bound saturates at
$\tO(n^{4/3})$ as $W$ grows. Four powers of two can force exponent $3/2$.
Appendix~\ref{app:bands} gives an upper bound for two ranges of
weights. In particular, for $\{1,A,B\}$ with $1\le A\le B$, the
space is at most $\tO(n^{4/3}\min\{A^{1/6},(B/A)^{2/3}\})$
and the general upper bound still applies. Can three well-separated
weights already force $\Omega(n^{3/2})$ space?

\paragraph{Beyond the exponents.}
There is a gap in logarithmic factors even for the two-pass value
problem. Can the extra $\sqrt{\log n}$ in the value lower bound
also be obtained when only a partition is required? Our per-arrival
bound leaves open the cost of recovery. Can one reduce the time from
the last update to a single optimum partition to $\tO(n)$ in the
two-pass algorithm without increasing space?

\paragraph{Parallel computation.}
For a graph stored as an explicit edge list, Appendix~\ref{app:parallel}
gives a CREW PRAM algorithm of depth $O(\log^3 n)$ and work
$O((m+n)\log^3 n)$, including the construction of covering trees.
Given a cover of logarithmic size, the depth drops to $O(\log n)$.
We also exhibit a family on which a specified greedy construction
with a fixed tie order needs $\Omega(\log^2 n)$ successive tree
choices. Can one construct such a cover in $O(\log n)$ depth with
near-linear work?

\appendix
\section{Proof of the residual estimate lemma}\label{app:tails}

We give details of a finite-precision implementation of
Lemma~\ref{lem:tail}. This avoids an assumption on the query
implementation of a general sampling primitive. Throughout this
section $x$ is the final nonnegative vector of weights incident to
one vertex, $d=\sum_i x_i$, and $\tau$ is the mass outside its $b$
largest entries. A separate counter gives $d$. Fix
$\gamma=\eta/100$. A binary prefix of a coordinate refers to its
fixed-length binary encoding. All sampling and hashing decisions are
fixed before the pass and independent of the covering trees.

\subsection{Recovering a head and estimating the residual}

At each prefix length use $O(\log n)$ independent rows of pairwise
independent hashing into $C b/\gamma$ buckets, rounded up to powers
of two with $C$ a sufficiently large constant. Each bucket stores
the sum of all updates to its coordinates. Estimate a prefix mass by
the minimum of the corresponding bucket sums. Although updates need
not preserve nonnegativity at intermediate times, the final estimates
never underestimate the true mass.

At each length at most $b$ prefixes meet the true head. For one
fixed prefix the chance of collision with another such prefix is
at most $b$ divided by the width. The expected noise from all other
prefixes is at most $\tau$ divided by the width. Markov's inequality,
independent rows and a union bound thus guarantee, simultaneously for
all prefixes, overestimates of at most $\gamma\tau/b$.

Starting at the empty prefix expand only children of retained prefixes,
keeping the largest $\lceil b+2b/\gamma\rceil$ estimates at each
length, or all if fewer exist. Every coordinate with
$x_i>2\gamma\tau/b$ survives. Its prefixes exceed that threshold,
and each competing prefix outside the head above that threshold has
mass greater than $\gamma\tau/b$. There are at most $b/\gamma$
of the latter. When $\tau=0$ all positive coordinates survive.
Keep the $b$ largest surviving leaf estimates $y_i$, with index set
$K$. The mass of missing true head entries before this last selection
is at most $2\gamma\tau$. Consequently
\[
 (1-\gamma)\tau\le d-\sum_{i\in K} y_i\le(1+2\gamma)\tau,\qquad
 x(\bar K)\le (1+3\gamma)\tau.
\]
Set $t=\frac34(d-\sum_{i\in K}y_i)$. Then $\tau/2\le t\le\tau$.
Use $y_i$ on the selected head, with total absolute error at most
$\gamma\tau$. If $t=0$, output zero elsewhere. We now condition on
a successful head recovery and $t>0$.

\subsection{Estimating arbitrary fixed subsets of the tail}

Let $U_0$ be a word-bounded upper bound on $d$. Run all dyadic
probabilities $p$ from one down to the first value at most $1/(2U_0)$.
For each probability use pairwise independent Bernoulli coordinate
sampling, independent of the head tables. A sampled coordinate sends
all its updates to this level. Let $\mathcal L$ consist of the powers
of two from 1 through $2^{\lceil\log_2 U_0\rceil}$ and let
$J=|\mathcal L|$. Use
\[
 \alpha=\lceil(100J/\gamma)^2\rceil,\qquad
 \xi=\gamma/(100J),\qquad
 K_0=\lceil 10^3\alpha J/\gamma\rceil .
\]
Within each probability level maintain the same type of prefix tables
as above with width $C(b+K_0/\xi)$ rounded up to a power of two.
Use fresh independent hashes. The entire construction so far updates
only a polylogarithmic number of counters per input change.

Define $f_1(z)=\min(z,1)$ and
$f_\ell(z)=\max(0,\min(z,\ell)-\ell/2)$ for $\ell\in\mathcal L$,
$\ell\ge2$. For integer $0\le z\le U_0$ these functions sum to $z$.
Each is 1-Lipschitz, bounded by $\ell$, and positive only at integer
inputs exceeding $\ell/2$.

For each scale $\ell$ use the smallest dyadic $p_\ell$ at least
$\min(1,\alpha\ell/t)$. Let $B_i$ indicate inclusion in that sample
and let $D_\ell$ be the sampled mass outside $K$. As $x(\bar K)$
is at most $(1+3\gamma)\tau$ and $t\ge3(1-\gamma)\tau/4$,
\[
 \E D_\ell=p_\ell x(\bar K)\le 3\alpha\ell .
\]
The probability that any $D_\ell>K_0\ell$ is at most $0.003\gamma$
by Markov's inequality and a union bound. Given the samples on this
event of bounded masses, at most $b$ prefixes at any length touch
$K$. The same collision argument as for the head shows that all
sampled prefix estimates overestimate by at most $\xi\ell$, with
additional failure probability at most $\gamma/100$. This argument
is conditional on the sampling, using independent table hashes.

From the root descend through prefixes of estimated sampled mass
greater than $\ell/2$. Outside prefixes meeting $K$, every such node
has actual sampled mass greater than $\ell/4$, so there are at most
$b+4K_0$ nodes to expand at each length. Impose that deterministic
budget and return zero for the tail in this trial if it is exceeded.
At each reached leaf $i\notin K$ with estimated mass $z_i$ add
$f_\ell(z_i)/p_\ell$ to the recovered coordinate. Unsampled leaves
cannot contribute on the good event. Sum over scales. If the resulting
mass exceeds $2t$, multiply the whole tail by a common factor so
that its mass equals $2t$.

\paragraph{Error for a fixed set $A$.}
With exact sampled frequencies the contribution at scale $\ell$ would be
\[
 V_\ell(A)=\sum_{i\in A\setminus K} B_i f_\ell(x_i)/p_\ell.
\]
This is unbiased for the contribution at that scale. At $p_\ell=1$
the variance is zero. Otherwise pairwise independence gives
\[
 \operatorname{Var}(V_\ell(A))\le
 \frac{\ell}{p_\ell}\sum_{i\notin K} f_\ell(x_i)
 \le 2\tau^2/\alpha .
\]
Hence the sum of the expected absolute deviations is at most
$J\sqrt{2/\alpha}\,\tau$. No independence across scales is needed.
On the good event, any coordinate affected by the frequency estimates
is sampled and has $x_i>\ell/4$. Each error is at most
$\xi\ell/p_\ell$. The unconditional expectation of this dominating
sum is at most $4\xi x(\bar K)$ per scale.

Since $x(\bar K)<2t$, clipping changes a subset sum by at most
the absolute error of the total tail before clipping. Apply the same
bounds with $A$ equal to the whole domain. On the failure event the
clipped estimate differs from the desired mass by at most $3\tau$.
For the displayed parameters the resulting expected absolute error
of a trial is below $\gamma\tau$. Indeed, in units of $\gamma\tau$
the two good-event costs and the failure cost together are at most
\[
 2(\sqrt{2}/100+0.08)+3(0.003+0.01)<0.23.
\]
Even with the rounding below this is less than $0.33$. Conditional
on the recovered head, take fresh samples and hashes in each trial.
Independent repetition
$O(\gamma^{-2}\log n)$ times and averaging the vectors give simultaneous
accuracy for any fixed polynomial family by Hoeffding's inequality
and a union bound. Include the head error to get the claimed bound.

\paragraph{Representation.}
The total, the coordinate updates and all table entries have polynomial
magnitude. The sampling probabilities have power-of-two denominators.
Clipped entries may be rounded down to multiples of $\gamma/(10n)$
after combining the scales for a coordinate within one trial. This
adds at most $\gamma/10$ error per trial, absorbed since $\tau\ge1$
on this branch. Round the repetition count up to a power of two.
These operations use polynomially bounded integer numerators and
denominators. The width and traversal bounds are $\tO(b)$ per vertex,
as are the number of nonzero reported entries and recovery time.
Failure of a consistency or size check may be charged to the failure
event. Pairwise independent hash functions with short seeds can be
implemented by random binary affine maps on fixed-length index strings.
The total space is $\tO(nb)$ bits and the total time is
$\tO(M+nb)$. This proves Lemma~\ref{lem:tail}.

\section{One pass and the linear lower bound}\label{app:endpoints}

\paragraph{One pass.}
Use Section~\ref{sec:gadget} with $r=c$ growing, $a=b=1$, both
selector tables all ones and singleton eligibility sets $S,T$ specified
by the receiver. Lemma~\ref{lem:forces} still applies with $\beta=2E$.
The first message from Alice must let the receiver answer an arbitrary
index in $r^2$ entries on a graph with $\Theta(r)$ vertices. For the
partition take the two binary copies. For the value take the single
copy of Section~\ref{sec:alphabet} with alphabet size $L=r$.

Here the bound follows directly from one-way indexing. For independent
uniform entries, fix the coins to attain success at least $2/3$ for
a uniform independent index $K$. If $A$ is Alice's message, then
\[
 I(X_K;A\mid K)=r^{-2}\sum_{u,v} I(X_{uv};A)\le H(A)/r^2.
\]
By Fano's inequality the left hand side is at least
$\log_2 L-H_2(1/3)-\tfrac13\log_2(L-1)=\Omega(\log L)$
for $L=2$ and for growing $L$, where $H_2$ is binary entropy.
This gives $\Omega(n^2)$ bits for a partition and
$\Omega(n^2\log n)$ for the value. Conversely, store all aggregate
weights in $O(n^2\log n)$ bits, then simulate the three-pass algorithm
on the stored nonzero weights. Its additional workspace is $\tO(n)$
bits, and the overall time is $\tO(M+n^2)$.

\paragraph{Any constant number of passes.}
Reduce from randomized
set disjointness~\cite[Theorem 1.2]{HW}. Use a unit triangle with
vertices $u,v,w$. Join each new vertex $z_i$ to $u$, additionally
to $v$ if Alice's bit is zero, and to $w$ if Bob's bit is zero.
An intersection gives a degree-one vertex and cut value one.
Otherwise every cut costs at least two, whether it splits the
triangle or keeps it intact. If only a partition is returned, check
whether it isolates some $z_i$ and exchange its index and the two
corresponding bits. A constant number of state transmissions and
$O(\log n)$ extra bits suffice. The simulation can also send the two segment lengths using
$O(\log n)$ bits. The linear lower bound for disjointness gives the
claimed $\Omega(n)$ space bound.

\clearpage
\section{A lower bound on public regular graphs}\label{app:extra}

This section isolates the role of the weights. The unweighted
support, the order of its edges, and at most thirteen possible
weights can all be given to the algorithm for free before the stream.
We count degrees in the support. Let $B$ be a cap on edge weight,
$\Delta$ a cap on degree and $\alpha$ a relative error target.
Omit the precision term for exact answers.

\begin{theorem}\label{thm:regular}
If $z=\min\{n^{1/2},\Delta,B^{1/5},\alpha^{-1/5}\}$ grows,
two passes require $\Omega(nz)$ bits even on simple connected regular
graphs of degree $\Theta(z)$, with the public information above.
The claim applies separately to a value within relative error
$\alpha$ and a partition of cost at most $(1+\alpha)\lambda$.
The optimum is unique. The order is fixed, not uniformly random.
\end{theorem}

\subsection{Simultaneously hiding several positions}

We first record a variant of Lemma~\ref{lem:hidden}. Let $K$ be a
random set of $j=O(1)$ distinct table coordinates, possibly correlated.
Its distribution is independent of the data and of the initially
independent fair table bits $V$. Each coordinate is in $K$ with
probability at most $\pi$. We force all bits in $K$ to one or all
to zero. Suppose the query information is a function of $K$, extra
independent coins and a random half-sample of the remaining table
bits, including their indices.

\begin{lemma}\label{lem:joint}
For any $s$-bit message $M$ of these tables, the two distributions
of $K$, query information and $M$ have total variation distance
$O_j(\sqrt{\pi s})$.
\end{lemma}
\begin{proof}
Start with a half-sample $R$ of all coordinates. Fix $R$, order the
remaining bits and expand the mutual information for a fixed $K$
disjoint from $R$ by its chain rule. Conditioning each term on all
earlier remaining coordinates can only increase it, by independence
of the bits. Averaging, with the indices fixed inside each information
expression, gives
\[
 \E_K\,[{\bf1}_{K\cap R=\varnothing} I(V_K;M\mid V_R)]
 \le \pi I(V_{\bar R};M\mid V_R)\le \pi s .
\]
Each $K$ avoids $R$ with probability $2^{-j}$. Consequently for the
actual half-sample excluding $K$ the mean information is at most
$2^j\pi s$. Conditional on the revealed record and $K$, this
information is the average divergence of the $2^j$ message laws
from their uniform mixture. Apply Pinsker to the two extreme laws
against the mixture, then the triangle inequality and Jensen.
\end{proof}

We use $t$ instances and an odd integer $a\ge3$. In each instance
Alice has independent data $X_{giu}$ with $g,i,u\in[a]$. Bob has
three bit tables. The group table has $a$ rows and $a^2$ addresses.
The row table has $a^2$ rows $(g,i)$ and $a$ addresses. The column
table has $a$ rows and $a^2$ addresses. Carol selects one address
and a row subset for each table of each instance. In one instance
the three restricted columns each have exactly one 1, with rows
$g,(g,i),u$. All other restricted columns contain only zeros. The
task is to return $X_{giu}$ in the selected instance.

Choose a uniform instance, $g,i,u$, and independent uniform
addresses. Force the three designated bits in that instance, and put
their rows into the query subsets. Each other zero at a selected
address is included independently with probability $1/2$. The bound
in Lemma~\ref{lem:joint} uses $\pi=1/(ta^3)$. In the null experiment
the target is uniform over all tuples compatible with the query
subsets, even given the tables. Every compatible tuple forces three
zeros and omits three coin tosses. In a given instance the numbers
of selected groups and columns are both $\Omega(a)$ except with
probability $e^{-\Omega(a)}$. Given the groups, an independent
quarter of their rows in expectation are selected, with forced
positions only helping. A second binomial tail bound gives
$\Omega(a^2)$ compatible rows. By Markov on the number of bad
instances, at least half the instances satisfy both bounds with high
probability as $a$ grows. The target is thus uniform on
$\Omega(ta^3)$ independent data bits. The removal of the decoder's
side information and the $2s$ data bound in Lemma~\ref{lem:hidden}
are unchanged. This proves the $\Omega(ta^3)$ communication bound.

\subsection{The fixed support}

Use two copies of each instance. A copy consists of $2a$ successive
units around a circle, first the $a$ row groups and then the $a$
columns. A unit has $L=32a$ vertices, half of them cores and half
private spacers. A row group uses $4a$ cores for its group selector,
$2a$ for its addresses and $4a$ for its row selectors and data.
A column uses $4a$ selector cores and $2a$ data cores. In place of
one column data pair use $a$ pairs, one for each within-group index
$i$. Each row connects only to the corresponding pair in each column.
Unused cores are padding. All labels are fixed in advance.

Make each unit complete and each consecutive pair of units complete
bipartite. Partition each unit into $L/2$ pairs, beginning with its
$a$ data pairs. For each nonconsecutive pair of units add a $K_{2,2}$
between each pair of equal index. For units opposite on the circle
add one perfect matching, shifted by one pair cyclically so it avoids
the edges already present. This gives degree
\[
 d=(L-1)+2L+2(2a-3)+1=100a-6 .
\]

In the first unit of each copy put four padding cores first, with
their spacers. Join the $2t$ copies in a path by degree-preserving
switches. For each join remove the edge on cores three and four
in the earlier copy and the edge on cores one and two in the next.
Connect the two pairs across the copies by two edges. These removed
edges never cross a competitive cut. To pad the vertex count take
$t=\lfloor(n-d-1)/(128a^2)\rfloor$. On the remaining $r\ge d+1$
vertices place the regular circulant of distances one through $d/2$,
and use the same switch with its edge $(0,1)$ and the last copy.
Deleting that edge leaves a spanning path in the circulant.

\subsection{The assignment of weights}

Every support edge receives base weight four. We describe increments
only to specify the final weights. Each edge is inserted once with
its final weight. The three players insert their fixed edge sets
in lexicographic order within each set. Put
\begin{align*}
 D&=2^{16}a^3,\qquad d'=2^{16}a^2,\qquad
 F=(6a-4)D+(3a^2-1)d',\\
 E&=4(F+D),\qquad \beta=(6a-4)E,\qquad
 P=5\beta,\qquad R=P+2(F+D).
\end{align*}
Alice uses the data matrices of Section~\ref{sec:lower}, including
the reference copy. Bob uses the same selector matrices as there,
with units $D,d',E$ for the group, row and column tables,
respectively. Each group has its own $a$ address pairs for rows.
The group and column selectors both use two arrays of $a$ pairs,
as in the column construction of that section.

Carol inserts all remaining edges. Inside each unit put padding
first. In a row group, order the group selector as a column selector
but insert the entire row construction between the two halves of
its split pairs. Specifically, put the unselected group pairs and
the two superscript-zero cores before the outer address segment.
Put the two superscript-one cores after the inner address segment.
Between address segments place the $a$ row bars as before. Each
available bar must belong to both a selected group and a selected
row. For a column, all its data cores of superscript zero go to the
left of the bar and all of superscript one to the right. Each core
is followed by its spacer. Close the cycle. These edges are present
in the public support and avoid the core-to-core edges already
assigned. Available row and column bars have increments $R$ and
$4\beta$. All other cycle edges, intercopy links, padding circulant
edges and links to that circulant have increment $8P$. Every
remaining edge has zero increment. The weight alphabet has size
at most $3+6+4=13$ and the largest weight is below $2^{30}a^5$.

\paragraph{Forcing the three positions.}
A copy has base weight at most $4(64a^2)(100a)/2=12800a^3$,
and its data increments sum to $8a^3$. Together these are below $D$.
Only the split group pays row and group selection costs. The correct
sum is $F$, with penalties $2D$ for a wrong group and $2d'$ for a
wrong row. The column cost including the bar is $P$ or $P+2E$.
The designated cut costs at most $2P+3(F+D)$. A heavy edge, four
available bars, two rows or two columns exceed this bound by the
same inequalities as in Lemma~\ref{lem:forces}. A wrong column or a
wrong group incurs a penalty greater than the total possible change
in data and base costs.

For the remaining case, moving the row back within the correct
group changes at most $32a$ vertices. It leaves the four anchors
unchanged. The base cost changes by at most $12800a^2$ and the
data cost by at most $8a^2$, together below $d'$. This local
comparison is needed because the bound for the entire copy is
too large for a row penalty. The two copies have the same base cost
on their designated partitions. Only edges between inseparable
anchors were removed. Their values still differ by two and the
winner is decoded as in Section~\ref{sec:lower}.

Choose the largest fitting odd $a$ with $128a^2+d+1\le n$,
$d\le\Delta$, $2^{30}a^5\le B$ and $2^{32}\alpha a^5\le1$.
Then $a=\Theta(z)$, $t=\Theta(n/a^2)$ and $\alpha\lambda<1/2$.
An approximate value rounds to the exact one and an approximate
partition is optimal. The three-table lower bound gives
Theorem~\ref{thm:regular}.

\section{The value of a supplied list of trees}\label{app:advice}

A list computed at the end of the first pass is useful only for
later measurements. A list known before the first update can be
used to accumulate exact fundamental weights during that pass.

\begin{theorem}\label{thm:advice}
Given a public list of at most $k\ge1$ trees on the vertex set,
with the promise that some global minimum cut 2-respects one of
them, the two-pass space complexity for the value or one optimum
partition is
\[
 \tT\big(n\min\{k,\sqrt n\}\big).
\]
The same expression holds for two-round cut queries. The lower
bounds hold even when every supplied tree is a Hamiltonian path
in the support, the graph is simple and connected, and the optimum
is unique. The list is public and the same for all inputs of the
given size in the construction.
\end{theorem}
\begin{proof}
For $k\le\sqrt n$, compute $H$ and all exact $d_e$ for every supplied
tree in the first pass. Apply Theorem~\ref{thm:tree} in the second.
The best candidate attains the true optimum. For larger $k$ ignore
the list and use Section~\ref{sec:two}. Section~\ref{sec:queries}
gives the analogous query bounds. If the promise covers every
optimum, the same resource bounds give the full cactus.

\paragraph{Correlated addresses.}
Let $a\ge3$ be odd. Use $t$ instances of the rectangular problem
of Section~\ref{sec:lower}, with $r=a^2$, $c=b=a$. Carol uses
the same two addresses $p$ and $(p,l)$ in all instances, with
$p,l$ independent and uniform in $[a]$. The row and column
subsets $S_g,T_g$ can vary by instance. Only one instance has
a 1 in each restricted column and each of those two 1s is unique.
Every other restricted column contains only zeros.

Choose a uniform target instance and uniform target data entry
within it. Force the two designated table bits together as in
Appendix~\ref{app:extra}. Each table coordinate is chosen with
probability $1/(ta^3)$, so Lemma~\ref{lem:joint} applies with
$j=2$. Given the query and the tables, in the null experiment
the target is uniform in the disjoint union of $S_g\times T_g$.
Each admissible choice forces two zeros and omits two coin tosses.
The common addresses are already fixed by the query. As before,
the union has size $\Omega(ta^3)$ with high probability when $a$
grows. For bounded $a$ and growing $t$, use concentration over the
independent nontarget instances. Thus the communication lower bound
is $\Omega(ta^3)$. The joint argument matters because fixing the
other address before varying $p$ would reveal $p$.

\paragraph{One order for all second coordinates.}
Use the two copies of the original asymmetric graph in each
instance, with
\[
 D=2^{12}a^3,\qquad F=3a^3D,\qquad E=4F .
\]
Add an initial and a terminal sentinel core in every copy, each
followed by a spacer. For each of the $a$ possible $p$, take the
original row and address order for $p$. Use indices from zero in
the following description of a column. Write $L_h,R_j$ for its
two arrays of selector pairs and $z$ for its data pair. Put all
$L_h$ with $h\ne p$ first. Follow these by
\[
 L_p^0,z^0,\quad
 R_0^0,R_0^1,R_1^0,R_1^1,\ldots,R_{a-1}^0,R_{a-1}^1,
 \quad L_p^1,z^1 .
\]
The chosen boundary for address $(p,l)$ goes between the two
cores of $R_l$, after the spacer of $R_l^0$. The order is independent
of $l$. Begin and end at the sentinels. Open each such cycle at its
closing edge and concatenate the paths in all copies, using links
from final spacers to the next initial sentinels. This defines $a$
public Hamiltonian paths.

\paragraph{Compensating for the order.}
At position $l$ there are two split pairs, $L_p$ and $R_l$.
In addition to the contributions in Lemma~\ref{lem:forces}, there
are $(a-1)(a-1-l)$ matrices between whole pairs on opposite sides.
Each contributes $6E$ irrespective of its bit. Set
\[
 \beta_l=(6a-4+6(a-1)(a-1-l))E,\qquad
 P=5\beta_0,\qquad R=P+2F.
\]
Give available row bars weight $R$ and available column bars
weight $P-\beta_l\ge4\beta_0$. A correct column now costs $P$
including its bar. A wrong column costs $P+2E$. In the actual
cycle for the hidden $p$ all other edges receive $8P$, as do
the links between copies.

To ensure every listed path belongs to the support, take the union
of all possible cycle edges in a copy and add weight four to each
edge of the union. Each final edge is inserted once. These edges
touch a spacer and are disjoint from the data and selector edges.
The number of vertices per copy is $m_0=16a^2+8a+4\le20a^2$.
The total added weight is at most $80a^3$ per copy, so its sum
with the data weight is below $D$. Lemma~\ref{lem:forces} applies
with the same upper bound $2P+3F$ on the designated cost.
The added weights are multiples of four and identical in the
two copies. The winning partition still reveals the bit, as does
the value modulo four.

The winning interval goes from a row bar to a column bar without
either sentinel. Thus it cuts exactly two edges of the listed path
for $p$. Append padding vertices to every path in the same order
by a path of heavy edges starting at the last spacer. Choose the
largest odd $a\le k$ with $2m_0\le n$ and
$t=\lfloor n/(2m_0)\rfloor$. Then $ta^3=\Theta(n\min\{k,\sqrt n\})$.
For $k=1,2$ fix $a=3$ and both addresses publicly. The coordinate
probabilities are at most $1/t$, and the null experiment still
gives $\Omega(t)$ positions with high probability. One public path
suffices. The simulation in Section~\ref{sec:queries} loses only
a logarithmic factor for cut queries.
\end{proof}

\paragraph{Counting check.}
With one instance there are $a^5$ possible intervals of the
data copy, obtained by choosing $p,l$ and both data indices. The
split data pairs identify both indices. The split row address and
the split right pair identify $p,l$. Every such interval can be
made the unique optimum on the common support. A tree has only
$O(n^2)$ choices of a boundary of size one or two, so $\Omega(a)$
public trees are needed to cover even this restricted family.
This counting observation alone would give no streaming lower bound.

\clearpage
\section{The number of distinct positive weights}\label{app:palette}

\begin{theorem}\label{thm:twolevels}
Suppose the final aggregate on each pair is in $\{0,1,W\}$, with
$W$ a known positive integer of polynomial magnitude. In two
passes the randomized space complexity, in bits, is
\[
 \tT\big(n\min\{W^{1/4},n^{1/3}\}\big).
\]
The upper bound handles signed increments and recovers the cactus.
The lower bound applies separately to the value and one partition
on simple insertion streams. For at most four positive weights,
even if they are powers of two, the worst-case complexity is
$\tT(n^{3/2})$.
\end{theorem}

The upper bounds in this section allow polynomial local computation.
We first give a general tool for graphs of maximum weight $B$.
Only final aggregate weights need be in the stated range.

\subsection{Contraction, spans and flags}

Use the same $H$ as in Section~\ref{sec:setup}, and compute
all degrees exactly. In $H$ take the common refinement of all
cuts of cost at most $1.04\lambda(H)$ with at least two vertices
on each side. These cuts can be enumerated one at a time by the
cover in that section since $1.04<17/16$. The partition preserves
all nonsingleton minimum cuts of $G$, and all its defining cuts
have cost below $1.1\lambda$ in $G$. Apply the contraction lemma
of Apers and Lee~\cite[Lemma 2]{AL} with parameter $0.1$.
Its family contains all these defining cuts since the minimum
weighted degree is at least $\lambda$. A coarser partition cannot
increase the crossing weight. Thus the total weight between
blocks is at most $100nB$ and, for $N>1$ blocks,
\begin{equation}\label{eq:kt}
 N\lambda\le200nB .
\end{equation}
If $N=1$ only singleton cuts need be tested. Otherwise compute a
new cover on the contracted $H$. If a nonsingleton optimum exists,
contraction preserves its value. All relevant cuts are therefore
covered. Even if none exists, every cut tested on these blocks
has true value at least $\lambda$. Keep the original $H$ for
witnesses.

Use Section~\ref{sec:rect} on the contracted tree, with one
modification. Let $e$ mark a different chain $Q$ only if it
contains a witness $f$ with $3J_{ef}>h_e$ in the contracted $H$.
This condition can be checked by enumeration. Count vertices in
a strip with their original multiplicities. The span of a row
sequence is the number of original vertices whose membership
changes between its first and last positions, and similarly for
columns.

\begin{lemma}\label{lem:span}
The total number of rows and columns is $\tO(N)$, and the sum of
their spans over all rectangles is $\tO(n)$.
\end{lemma}
\begin{proof}
Only the span bound needs proof. Fix an original vertex at
contracted node $v$. A chain $P$ whose span contains $v$ has an
edge on the root-to-$v$ path. There are $O(\log N)$ such chains.
Same-chain bisections charge $v$ at most a constant number of
times per level. For other chains $Q$ let $z$ be the projection
of $v$ onto $P$. The selected rows on $P$ must straddle $z$.
An attachment at $z$ is excluded by the split into arms. Treat the
two possible sides of attachment separately.

For each $Q$ on the chosen side, take a selected row $e_Q$ on
the opposite side of $z$, and its witness $f_Q$ on $Q$.
Take $X_Q,Y_Q$ to be the components beyond $e_Q,f_Q$ away from $z$.
The $X_Q$ are nested and disjoint from all $Y_Q$. The $Y_Q$
are laminar. In the contracted sparsifier,
$w_H(X_Q,Y_Q)>c_H(X_Q)/3$. For an antichain of $Y$'s sort the
corresponding $X$'s by inclusion, breaking ties arbitrarily. Put
$m_i=w_H(X_i,Y_i)$ and $M_i=\sum_{j\le i}m_j$. The disjointness
of the $Y$'s gives $c_H(X_i)\ge M_i$, so
$m_i>M_i/3$ and $M_i>(3/2)M_{i-1}$. Polynomial integer weights
after scaling bound the antichain size by $O(\log n)$. In a chain
of $Y$'s all witness edges are on one simple path and from distinct
heavy-light chains, so its size is $O(\log N)$. Grouping by
nesting depth proves the claimed polylogarithmic multiplicity.
\end{proof}

Fix a parameter $K\ge1$. Maintain the summary of
Lemma~\ref{lem:tail} with $b=K$ and, independently, the for-each
cut summary of~\cite[Theorem 2]{LNSW} with accuracy
$\eps=1/(10^5K)$. They cost $\tO(nK)$ bits. The trees and all
possible interval descriptions are independent of these summaries.
Use inverse-polynomial failure probability to cover the entire
polynomial family. Let $\widehat\lambda$ be the least estimated
cost including the fundamental cuts and the exact singleton cuts.
Flag an entry if its estimate is at most
$((1+\eps)/(1-\eps))\widehat\lambda$. Every optimum is flagged.
Every flagged entry has true cost at most $\lambda+\delta$, with
$\delta=5\eps\lambda$. Flags can be recomputed as needed.

\subsection{Recovering the interior of a flagged matrix}

Consider any subfamily of flags of cost at most $\lambda+\delta$,
where the parameter $\delta$ may now be smaller. In one $p\times q$
matrix put
\[
 f_j=\min\{i:(i,u)\text{ flagged for some }u\le j\},\qquad
 l_j=\max\{i:(i,v)\text{ flagged for some }v\ge j\},
\]
using $p+1,0$ for empty sets. Both sequences are nonincreasing.
Write $A_i$ for the strip of the row step $i$ to $i+1$ and $B_j$
for the strip of the analogous column step. For $s<t$ the columns
with $f_j\le s$ and $l_j\ge t$ form an interval $J(s,t)$. If this
is $[u,v]$, then
\begin{equation}\label{eq:budget}
 \sum_{s\le i<t,\ u\le j<v} w_G(A_i,B_j)\le\delta .
\end{equation}
Indeed some flags $(s',u')$ and $(t',v')$ satisfy
$s'\le s,u'\le u,t'\ge t,v'\ge v$. Twice the mass on the larger
box equals $M_{s'u'}+M_{t'v'}-M_{s'v'}-M_{t'u'}$, at most $2\delta$.
Mass is nonnegative and an empty box has mass zero.

Group rows greedily into consecutive groups with at most $K^2$
rows and span at most $L=\lceil nK^2/N\rceil$. The total number
of groups beyond the first of each matrix is $\tO(N/K^2)$.
In fact each new group either follows $K^2$ rows or the distance
between the two group starts exceeds $L$. Apply Lemma~\ref{lem:span}.

For a group $I$ take the columns $J$ with $f_j\in I$, and separately
those with $l_j\in I$. Each is an interval. On $I\times J$ apply
the local filtering of Section~\ref{sec:two}, subdividing each axis
to span at most $K$. With spans $a_I,b_J$ this takes
\[
 \tO\big(|I|+|J|+|I|b_J/K+|J|a_I/K\big)
\]
exact tests. For either envelope these column intervals are
disjoint. Summing gives $\tO(N+K^2 n/K+LN/K)=\tO(nK)$ tests.
This handles the groups containing the first and last envelope
positions in every nonempty column.

The remaining full groups between those two groups form the interior
of column $j$. Query the true value at its first row, if any.
Each adjacent row gap is assigned to its containing group $[s,t]$
or to the two-row interval across a group boundary. Only matrices
with at least two groups need this step. For such a segment with
$J(s,t)=[u,v]$, query all $M_{i,u}$ for $s\le i\le t$.
Also recover the nonnegative vector in~\eqref{eq:budget}. Its
support size is at most $\lceil\delta\rceil$. The identity
\[
 M_{i+1,j}-M_{i,j}= M_{i+1,u}-M_{i,u}
        +2\sum_{u\le h<j} w_G(A_i,B_h)
\]
recovers all needed entries. Whenever that gap is used, the
column lies in the segment's interval $J(s,t)$, including for
a gap between groups.

Each edge update contributes to at most one coordinate in the given
segment. For a known support budget $b_0$, hash coordinate codes $z$
to $O(1+b_0)$ buckets, repeating independently $O(\log n)$ times.
Store moments of orders zero, one and two in each bucket. In a
positive-mass bucket with moments $(m_0,m_1,m_2)$, equality
$m_1^2=m_0m_2$ identifies a unique positive coordinate, namely
$m_1/m_0$, by nonnegativity. Each positive coordinate is isolated
with high probability in some repetition. After deduplication check
that the recovered total equals the recorded total. This last check
prevents fabricated values even if the supplied budget is too small.
In that case skip dependent entries. In the usual case take
$b_0=\lceil 6\eps\widehat\lambda\rceil$ for the initial flags.
The total space, including the endpoint tests, is
\begin{equation}\label{eq:profiles}
 \tO\big(nK+(N/K^2)(1+b_0)\big)
 =\tO(nK+N\lambda/K^3).
\end{equation}
All exact measurements fit in the second pass. The possibly
quadratic list of recovered entries need never be stored. Scan
it in memory and keep the best label for each vertex or original
sparsifier edge, using expanded block intervals. Only genuine
minimum cuts can win, and Section~\ref{sec:two} retains every
required label on an endpoint rectangle. In particular,
$K=\lceil B^{1/4}\rceil$ and~\eqref{eq:kt} give a two-pass
$\tO(nB^{1/4})$ upper bound for arbitrary positive integer weights
at most $B$.

\subsection{Two positive weights}

Take $K=\lceil n^{1/3}\rceil$. For $W\le K^4$ the preceding result
already suffices. If $N\le4n/K$, query all $O(N^2)$ pairs per
tree. If $\widehat\lambda N\le 10^5 nK^4$,
use~\eqref{eq:profiles}. In every remaining case,
\[
 W>400K^4,\qquad \lambda\le 50KW,\qquad \delta\le0.0025W .
\]
Divide the axes of each matrix into segments of span at most $K^2$.
A flag is interior for the present test if it has a strict predecessor
and successor in its row segment and also a strict predecessor and
successor in its column segment. Here both coordinates increase
strictly. The two pairs of witnesses may differ. Query all flags
failing this test. In each row segment the flags lacking a predecessor
form an antichain even across all columns, and likewise for successors
and for column segments. Thus the cost across all matrices is
$\tO(N+Nn/K^2)=\tO(nK)$.

\paragraph{A common count of heavy edges.}
At an interior flag take its row predecessor and successor.
Let $A,A'$ be the successive left strips. By~\eqref{eq:posi},
$c(A),c(A'),c(A\cup A')$ lie in $[\lambda,\lambda+2\delta]$,
so $w_G(A,A')\ge\lambda/2-\delta$. These edges cross the flagged
cut. The column witnesses give a disjoint set of crossing edges of
at least the same weight. Each of the two sets lies within at most
$K^2$ original vertices, and thus contains at most $K^4$ unit weight.
The heavy weight in each set lies in the interval
\[
 [\lambda/2-\delta-K^4,\ \lambda/2+2\delta+K^4].
\]
Its length is less than $W$, so it contains at most one multiple
of $W$. The rest of the cut cannot contain a heavy edge. Consequently
all interior flags in all matrices have exactly the same number
$t\le51K$ of heavy edges.

\paragraph{Subtracting only the heavy edges of a fixed cut.}
In the first pass also store a second independent for-each sketch
of the same accuracy and $O(\log n)$ independent hash tables
per incidence row. Use the same edge hashes for all rows, with
$C K$ buckets for a large constant $C$, storing signed incidence
sums. Adding the vertex rows over a flagged shore cancels all
internal edges. The absolute mass of the remaining vector is at
most $51KW$. For each edge, the expected absolute collision noise
is at most $51W/C$. Markov, a median and a union bound give error
below $W/8$ for all coordinates of all required cuts. Enumerating
coordinates and thresholding at $W/2$ recovers their heavy edges.

Copy the second sketch, append updates deleting those $t$ edges,
query the same shore and discard the copy. The modified graph is
nonnegative. The set of modified streams and the associated queries
are independent of that sketch. Its for-each guarantee applies
simultaneously by a union bound. No individual update needs to specify
the final weight class.

If an optimum occurs among the first interior flags,
$\mu=\lambda-tW$ is their least residual value. Apply the flag rule
again to residual estimates within this family. The retained costs
are at most $\lambda+\delta'$ for $\delta'=5\eps\mu$.
Query the flags failing the interior test on this new set. If any
interior position remains, repeat the two-strip argument. Its two
disjoint sets together have mass at least $\lambda-2\delta'$ and
at most $tW+2K^4$. Hence
$(1-10\eps)\mu\le2K^4$ and $\delta'\le K^3$.
Apply the envelope construction to these final interior flags with
budget $b_0=K^3$. The total space is $\tO(nK)$.
If the first interior family contained no optimum, all essential
answers were already covered. Verified recovery ensures no spurious
value can alter them.

\paragraph{Matching lower bound.}
Use $t$ instances with $r=a^2$ rows and $r$ columns. Each selector
table has $r$ rows and $a^2$ addresses. The hidden-pair argument
of Lemma~\ref{lem:joint} uses $\pi=1/(ta^4)$, with independent
addresses and the same uniform target argument as in
Appendix~\ref{app:advice}. It gives $\Omega(ta^4)$ bits.
Use two copies per instance. Every row and column now uses a private
column-style selector of unit $W\ge8a^4$ and a data pair.
Set $c=4a+2$, the number of logical cores in such a block. Put the
unselected pairs first, followed by the three selected superscript-zero
cores, a bar, and the three superscript-one cores. Place all row
blocks and then all column blocks in cyclic order. Between consecutive
bars there are exactly $c$ cores.

Replace each core by sixteen clones. Realize a data edge of weight
$j$ by $j$ unit edges and a selector edge of weight $jW$ by $j$
heavy edges on distinct pairs of corresponding clones. Carol joins
all $16c$ clones between consecutive bars to $16c$ fresh auxiliary
vertices by a complete bipartite graph of weight $W$ per edge.
Across a bar match the two adjacent auxiliary groups using $4c$
heavy edges for an available bar and $16c$ otherwise. In the former
case add a path of $12c$ heavy edges within the next auxiliary group
to keep the stream length fixed. Join consecutive copies by matchings
of $16c$ heavy edges between their first auxiliary groups.

The two designated bars cost at most
$8cW+2(6a-4)W+8a^4<12cW$. Splitting an internal bipartite graph
costs at least $16cW$, as does crossing a forbidden bar or a
connecting matching after contraction. Four available bars cost
at least $16cW$. Every other two-bar cut pays at least one extra
$2W$ in selectors, exceeding the data weight. The two copies differ
by two. Subtract $8cW+2(6a-4)W$ before taking the value modulo
four. Each instance has $128a^2c$ vertices. Choose the largest
fitting $a$ with $8a^4\le W$ and use as many full instances as
possible. Attach each padding vertex to all $16c$ vertices of one
auxiliary group. This gives the claimed bound, with the disjointness
bound of Appendix~\ref{app:endpoints} covering bounded parameters.

\subsection{Four powers of two}

Use the binary construction of Section~\ref{sec:lower} with odd
$a\ge3$, $r=a^2$, $b=c=a$. Divide rows into $a$ consecutive groups
of size $a$, each with its own address pairs. In each group use the
outer address segment, the row bars and the middle address segment
in this order, using the same address. Put all columns last. Only
the split row group pays for its row selectors. Write $P_2(x)$
for the smallest power of two at least $x$. Set
\[
 D=P_2(8a^3),\quad F=3a^2D,\quad E=P_2(4F),\quad
 \beta=(6a-4)E,\quad H_0=P_2(\beta).
\]
Use logical row and column bar weights $5H_0+E$ and $4H_0$,
with $40H_0$ for forbidden bars and the bridge. Add
$(H_0-\beta)/E<6a-4$ logical edges of weight $E$ in each column
from its data core of superscript one to cores before the bar.
Go cyclically through the $4a-1$ available cores, at most twice
per pair. These contributions raise the correct column selector
cost to $H_0$. The designated total is at most $10H_0+E+F<11H_0$.
Two rows or two columns cost at least $10H_0+2E$, and wrong
positions in a mixed pair cost at least $2D$ extra. The decoding
is unchanged.

Replace each logical vertex by a clique of sixteen vertices with
weight $H_0$ per edge. Realize every logical cost by distinct pairs
between the corresponding cliques, using only $1,D,E,H_0$.
For example, a row bar takes five edges of weight $H_0$ and one
of weight $E$. No clique pair requires more than forty edges.
A split clique costs at least $15H_0$. To fix the stream length,
give each clique a private identical clique attached by forty
edges of weight $H_0$. Assign each directed cycle step to its starting
vertex. For an available row or column bar add respectively 34 or
36 further edges to its private connection. Each step now accounts
for exactly forty edges including this padding. All such pairs fit
in the available 256 positions. Padding vertices can be linked to
an entire clique with $H_0$ edges. The resulting graph is simple,
has $\Theta(a^2)$ vertices and maximum weight $O(a^6)$.
Lemma~\ref{lem:hidden} gives $\Omega(a^3)$ bits, completing
Theorem~\ref{thm:twolevels}.

\section{Two ranges of weights}\label{app:bands}

Exact equality of the heavy weights in Appendix~\ref{app:palette}
can be relaxed. We first show how to control the additive error on
a cut using only the weight left after deleting its largest edges.
This is a for-each guarantee. We apply it simultaneously to a
polynomial family fixed independently of the summary.

\begin{lemma}\label{lem:cutresidual}
Let $\tau(S)$ denote the mass of the cut of $S$ outside its $K$
largest edges, or zero when there are at most $K$ such edges.
In a single pass using $\tO(nK)$ bits one can recover, with high
probability, numbers $r,\widehat c$ for each prescribed $S$ satisfying
\[
 \tau(S)/2\le r\le3\tau(S),\qquad
 |\widehat c-c_G(S)|\le\tau(S)/(1000K).
\]
The computation may take polynomial time.
\end{lemma}
\begin{proof}
Use the signed incidence rows of Appendix~\ref{app:palette} and
sum them over $S$. This yields the signed vector of crossing edges,
and the possible sign of each coordinate is known. Write
$\tau=\tau(S)$ and $\gamma=1/100$. With $O(\log n)$ rows of
$CK$ buckets and sufficiently large $C$, every coordinate can
be estimated within $\gamma\tau/K$. For a fixed coordinate,
one row avoids the other top $K$ entries and has at most this much
absolute remaining collision mass with probability at least $0.9$.
Use medians, restore signs to estimate magnitudes, and truncate at
zero. Enumerate all potential crossing edges, keeping only the $K$
largest estimates $y_e$ with index set $F$. Pairing omitted head
entries with their replacements gives
\[
 \tau\le w(\delta_G(S)\setminus F)\le (1+2\gamma)\tau .
\]

In an independent linear norm summary subtract the signed $y_e$ at
each $e\in F$. The resulting vector can have negative entries.
Its $\ell_1$ norm $D$ is between $\tau$ and $(1+3\gamma)\tau$.
Use a constant-factor norm estimate $r\in[D/2,2D]$, including
a linear zero test. For example the estimators of
\cite[Lemmas 2.5 and 2.6]{LNSW} with constant-size averaging and
median amplification suffice. The vector has integer coordinates,
so exact zero can be distinguished by a polynomial fingerprint
with inverse-polynomial error. This norm summary, like the hash
tables, is stored as common measurements on the vertex incidence
rows. Its randomness is independent of the provisional estimates.

For a safe subtraction define, for $e\in F$,
\[
 z_e=\max\{0,\lfloor200K(y_e-r/(10K))\rfloor\}.
\]
Then $0\le z_e\le200K w_e$ since $r\ge\tau/2$.
Maintain an independent copy of the for-each algorithm
of~\cite[Theorem 2]{LNSW} on the stream scaled by $200K$.
For this query clone its state and append updates $-z_e$.
The resulting graph has nonnegative final weights. Its cut value
divided by $200K$ lies between $\tau$ and
\[
 (1+3\gamma)\tau+r/10+1/200\le 2\tau
 \qquad(\tau\ge1).
\]
For $\tau=0$ all estimates of the head are exact, $r=0$, and the
modified cut is zero. Query at relative accuracy $1/(2000K)$,
divide by $200K$ and add back the known removed mass. The modified
streams and queries are independent of this last estimator. A union
bound proves the lemma.
\end{proof}

\begin{theorem}
Suppose every positive aggregate weight belongs to $[1,L]$ or
$[U,RU]$, where $L,R\ge1$ are given and $U$ need not be known.
A two-pass algorithm recovers the exact value and the cactus in
\[
 \tO\!\left(n\min\{\sqrt n,\ n^{1/3}\max(R^{2/3},L^{1/6})\}\right)
\]
bits with high probability.
\end{theorem}
\begin{proof}
Take $K=\lceil n^{1/3}\max(R^{2/3},L^{1/6})\rceil$.
If $K>\sqrt n$, use the general bound. Perform the contraction
in Appendix~\ref{app:palette}. If $N\le500\sqrt{nK}$, query
all pairs of each contracted tree. Otherwise flag all positions
whose cost in the original sparsifier is at most $1.04\lambda(H)$.
Their true costs are at most $1.1\lambda$. If any edge exceeds
$L$, the maximum weight is at most $RU$, and every flagged cut
has at most
\[
 1.1\lambda/U\le220nR/N<R\sqrt{n/K}\le K
\]
edges above $L$, by~\eqref{eq:kt}. This is automatic if none exceeds
$L$.

Compute the estimates of Lemma~\ref{lem:cutresidual}. Process
positions with zero residual exactly in memory. Group the other
positions by $r\in[T,2T)$ for dyadic $T$, so that
$T/3\le\tau\le4T$. In each group retain the flags with estimated
cost within $2T/(250K)$ of the least estimate in that group.
If the group contains a global optimum all such optima survive,
and the retained costs are at most $\lambda+\delta$ with
$\delta=4T/(250K)$. The estimate and membership can be recomputed
as needed.

Divide each axis into segments of span at most $s=\lceil n/K\rceil$.
Use the interior test of Appendix~\ref{app:palette} on these retained
flags within one group at a time. Query the noninterior positions
directly, at total cost $\tO(nK)$ since each axis has at most
$1+K$ segments. If the group contains an optimum and some position
is interior, the two local sets of edges for this position have
total weight at least $\lambda-2\delta$. Outside them there is at
most $3\delta$ mass. Inside there are at most $2s^2$ pairs.
Every edge of weight above $L$ disappears when the largest $K$
entries are removed. Hence
\[
 T/3\le\tau\le 2Ls^2+3\delta,\qquad T\le12Ls^2 .
\]
It follows that $\delta=O(Ln^2/K^3)=O(K^3)$ since $K^6\ge n^2 L$.
Use the envelope method with budget $O(K^3)$ on each group's
remaining positions. Its row grouping still uses the parameters
$K^2$ and $\lceil nK^2/N\rceil$, distinct from the span $s$ in
the interior test. For groups without an optimum, total-mass
verification rules out incorrect reconstructed values. There are
only $O(\log n)$ groups and all exact measurements share pass two.
\end{proof}

For weights in $\{1,A,B\}$ with $1\le A\le B$, choose
$(L,R)=(A,1)$ or $(1,B/A)$. The extra factor over $n^{4/3}$
is at most $\min\{A^{1/6},(B/A)^{2/3}\}$ up to logarithms.
When either $A$ or $B/A$ is polylogarithmic the resulting worst-case
exponent is $4/3$ for that class allowing up to three weights.
The two-weight lower-bound family already lies in each class.
This does not resolve the case of three well-separated scales.

\section{Parallel recovery from a stored graph}\label{app:parallel}

Consider an explicit edge list of a connected graph with $m$ edges.
The following resource bounds refer to parallel steps and work on
that stored list.

\begin{theorem}\label{thm:parallel}
For a supplied tree, the complete certificate of
Theorem~\ref{thm:tree} can be computed deterministically on a CREW
PRAM in $O(\log n)$ depth and $O((m+n)\log^2 n)$ work. Given
$k=O(\log n)$ trees covering every minimum cut, the entire canonical
cactus can be recovered in $O(\log n)$ depth and
$O((m+n)\log^3 n)$ work. Including tree construction gives a
randomized $O(\log^3 n)$ depth bound at the same total work, with
high probability.
\end{theorem}

\subsection{Local marks in sorted lists}

We use parallel sorting in $O(\log N)$ depth and $O(N\log N)$
work~\cite{Cole}, and standard prefix and segmented reductions.
To number the tree, sort oriented edges into cyclic adjacency lists.
In the Euler tour the successor of $(u,v)$ leaves $v$ immediately
after the reverse edge in this cyclic order. Break the tour at the
root and use pointer doubling to assign positions. First visits,
prefix sums and exit times give parents, depths, preorder and
subtree endpoints. Tabulate ancestors and segment minima of
fundamental weights by doubling. For any directed simple path a
lowest common ancestor splits it into two upward paths, one
reversed. Decompose these into $O(\log n)$ tabulated segments
and descend the first qualifying segment in traversal order.
Each of the three position searches in Theorem~\ref{thm:tree}
uses $O(\log n)$ work and depth, including the search after the
first equal edge.

Set $H=G$. Copy each directed edge point to the ancestors of its
first coordinate in a balanced segment tree. Sort the copies by
segment, second coordinate and unique index, and form prefix
sums within each list. This costs $O((m+n)\log^2 n)$ work and
$O(\log n)$ depth. A rectangle is answered by decomposing its first
coordinate and searching all corresponding lists concurrently.
This takes $O(\log^2 n)$ work and $O(\log n)$ depth per rectangle.

For a side $A$ of $T-e$, take the points with first coordinate in
$V\setminus A$ and second coordinate in $A$. The preceding
decomposition gives $O(\log n)$ contiguous groups in sorted lists.
Their total mass is $d_e$. Compute all such totals before the
position searches. A binary search for a global quantile using
successive rectangle queries could cost quadratic logarithmic depth.
We instead choose eight positions separately in each group of
positive mass $W$, at multiples $jW/8$ for $1\le j\le8$.
They are found by independent binary searches in the prefix arrays.

For each position use the path from the endpoint of $e$ in $A$
to the selected vertex. Give weight $W/8$ to the corresponding
answer of each of the three searches, if it exists. Sum votes
separately for the three types. For a required position $f$,
all vertices of its outward branch vote for it. Within each group
that branch is a cyclic interval in the order of the second
coordinates. The grid of eight positions undercounts its mass by
at most $W/8$, including groups with repeated vertices. Thus a
required answer receives at least
$I_{ef}-d_e/8\ge3d_e/8>d_e/3$.
Keeping votes strictly above $d_e/3$ gives at most two answers of
each type per side. Sort and join the records to enforce the mutual
tests and evaluate the exact pairs by rectangles.

The auxiliary graph of Theorem~\ref{thm:tree} is a union of paths.
Use both orientations of each link. The successor is the next
nonbacktracking link, or null at an end. Doubling gives both
terminals and distances. Orient by the smaller endpoint ID and
sort by component and distance to obtain the lists. All voting,
joining and list construction fits the stated tree bounds.

\subsection{Parallel label recovery}

Use the witnesses of the entire graph. For each winning tree, retain
the $O(n)$ descriptors of Section~\ref{sec:listlabels}. The two types of
two-dimensional queries used there require, for each point, the
least key of a rectangle covering it. We give the parallel details
because a sequential sweep does not establish the depth bound.

For $L$ rectangles and $Q$ query points on $[n]^2$, copy a rectangle
into the canonical segments of its first interval. Copy a point
to every ancestor of its first coordinate. Sort point copies
by node, second coordinate and point ID. Within each node, find
the range $[a,b)$ of point indices covered by a rectangle's second
interval using two binary searches. Skip empty ranges. With
$h=\lfloor\log_2(b-a)\rfloor$, report its key on the two blocks
of length $2^h$ starting at $a$ and $b-2^h$. Their union is the
range and repeated votes do not affect a minimum.

Sort these votes by node, starting index and level, then reduce
equal keys before writing. Make a table of the minimum vote at
every legal starting index and power-of-two length in each list.
There are $O(Q\log^2 n)$ entries. Only the sparse votes are sorted.
Sweeping levels from large to small, a block of length $2^h$
starting at $a$ reads the two possible parents of twice its length,
starting at $a$ and $a-2^h$, ignoring invalid indices. It takes
their minimum with its own value. Every entry has a single writer.
At length one, reduce the copies of each point to get its answer.
The total work is $O((L+Q+n)\log^2 n)$ and depth is $O(\log n)$.

Run this procedure in parallel on the trees, combine the minimum
keys over trees, then repeat for the ordered witness tests of
Section~\ref{sec:cactus}. The resulting paths of adjacent unions
are ordered by pointer doubling. For a parent query, assign
intervals to canonical nodes and points to ancestors as above.
In each node sort by decreasing size, placing threshold queries
before labels of the same size. Prefix minima then answer the
strict-size condition. Reduce the answers for each original query
and use the neighboring path labels to locate the child slot.
Sorting children by parent and slot avoids conflicting writes.

An arbitrary Euler order on the hierarchy makes each subtree an
interval. Prefix sums give its size, and a doubling table for
interval minima gives its least vertex. Sort ordinary children
and orient cycles by these minima. A second Euler traversal in
the resulting order gives a preorder. Sorting by depth and then
preorder gives canonical breadth-first indices. The vertex map,
bridge edges and cycle records now use only prefix allocation
and independent writes. This takes a constant number of logarithmic
depth stages. The two-dimensional work is incurred once per tree
up to a constant factor.

\subsection{Building the cover}

We include the scale choice for the sampling and packing construction
of Karger~\cite{Kar}. Run all dyadic $K$ from one up to the first
power of two at least the total edge weight in parallel. Put
$L=\lceil C\log_2 n\rceil$. At each scale make $L$ independent
trials per edge $e$, each creating a unit copy with probability
$\min(w_e,K)/K$. Write $X_K$ for that multigraph and $G_K$ for the
graph with weights capped at $K$.

Capping for $K\ge\lambda$ preserves the minimum value and every
original minimum cut. For $\lambda\le K\le8\lambda$, with high
probability every cut of $X_K$ has size within $1\%$ of its
expectation $(L/K)c_{G_K}(S)$. To see this, group cuts of $G_K$
by costs in $[j\lambda,(j+1)\lambda)$. Their expectations are
at least $jL/8$, giving failure probability
$2\exp(-\Omega(jL))$ per cut. There are at most $n^{O(j+1)}$
cuts in the group. Indeed, regard weights as multiplicities and
contract random edges to $b=2(j+1)$ vertices. A fixed cut survives
with probability at least
$\prod_{s=b+1}^n(1-b/s)=1/\binom nb$, and a random final bipartition
selects it with probability at least $2^{-b}$ conditional on
survival. Use the trivial count for $b\ge n$. Summing the failure
bounds proves the claim. At $K>8\lambda$ one fixed original minimum
cut has expectation below $L/8$, so its sampled size is below $L/5$
with high probability, jointly across these scales.

Discard disconnected samples. At each remaining scale choose $R$
equal to the smallest power of two at least
$100L\lceil\log_2(mL+n)\rceil$. Start with zero loads and repeat
$R$ times, taking a minimum spanning tree for the current loads and
incrementing its edges. Let $h=\lambda(X_K)$, $m'$ its edge count
and $b_K$ the maximum final load. For any nonnegative lengths, an
MST has length at most $2/h$ times the sum of all lengths. Indeed
if the edges of length at most $x$ have $c>1$ components, at least
$ch/2$ edges are longer, while Kruskal takes exactly $c-1$ longer
edges. Integrate in $x$.

With $q=1.1$, an MST for loads is also one for $q$ raised to the
loads. The potential $\Phi=\sum_e q^{\mathrm{load}(e)}$ increases
by at most $0.2\Phi/h$ in one step. Hence
\[
 q^{b_K}\le m'\exp(0.2R/h),\qquad
 \frac{b_K h}{R}\le\frac{h\ln(m')/R+0.2}{\ln(1.1)} .
\]
For $\lambda\le K\le8\lambda$ we have
$h\in(1\pm0.01)L\lambda/K$, so the ratio is below $2.3$.
Choose the largest retained $K$ with $b_K\le5R/L$.
The first dyadic $K\ge\lambda$ passes because $h\ge0.495L$.
Larger scales above $8\lambda$ fail because every tree must cross
a cut having fewer than $L/5$ copies. At the chosen scale any
original minimum cut has average tree boundary size at most
$2.3(1.01/0.99)<2.4$. Every tree crosses it, so more than $30\%$
of the trees cross it at most twice. Sample $O(\log n)$ of these
trees with replacement. The preceding counting argument and a union
bound give simultaneous coverage.

Parallel copies of an edge always have loads at two consecutive
levels or one level. Keep their multiplicity, the minimum load and
the count at that minimum. The MST computation uses one representative
per edge. A chosen edge decrements that count, raising the minimum
and resetting the count when it vanishes. Each step therefore uses
$O(m+n)$ work and $O(\log n)$ depth by the randomized parallel
minimum spanning forest algorithm of Pettie and
Ramachandran~\cite{PR}. Use fresh coins, enforce the resource
bounds and union bound the failure probabilities. Initial adjacency
sorting, compaction, sampling, recording trees and maximum reductions
fit the same overall bounds. The $O(\log n)$ scales run in parallel,
each with $O(\log^2 n)$ successive steps. This proves
Theorem~\ref{thm:parallel}.

\subsection{A limitation of one greedy implementation}

Consider the rule that starts with zero loads, applies Kruskal
to the loads using a fixed secondary order, and increments all
selected edges. The following example develops the rooted-tree
idea of Arkhipov and Kolmogorov~\cite[Remark 3.5]{AK} for the
threshold of two crossings.

\begin{proposition}
There are simple unweighted graphs with a unique minimum cut of
size $\lambda=\Theta(\log n)$ and fixed secondary orders for which
the first $\Omega(\lambda\log n)$ greedy trees each cross that
cut exactly three times.
\end{proposition}
\begin{proof}
Begin with a complete ternary tree of height $h\ge2$. On the
$3^h$ leaves in cyclic order add the cycles of steps one and two.
They are edge-disjoint. Separating leaves costs at least four.
A nonempty set $S$ of internal vertices has boundary at least
$4|S|-1-2(|S|-1)=2|S|+1$. Thus the root is the unique minimum
cut of size three. Order tree edges by increasing depth of the
child, before both leaf cycles. After $j$ trees, edges down to
depth $h-j+1$ have load $j$ for $1\le j\le h$. Indeed the first
tree is the original tree. In the next step each child at depth
at most $h-j$ is internal, and its three downward edges have the
same load but follow its entering edge. The child is isolated
when that entering edge is considered. The induction follows.

Make $p=h$ parallel copies of every edge, preserving the primary
edge order among ties. Each original greedy tree repeats in
projection for exactly one group of $p$ steps. At the beginning of
a group all copies of each edge have equal load. Until the group
is finished, at least one copy of each chosen edge still has its
initial load. The projected Kruskal order therefore stays unchanged.
The multigraph has maximum degree at most $q=5p$.

For any graph of maximum degree $q$, its minimum load after $s$
steps is at least $\lfloor s/q\rfloor$. If an edge at minimum
load is skipped, some other edge at its endpoint with the same
load has already been selected. That edge leaves the minimum
level, so at most $q-1$ such postponements are possible at this
level. Hence the entire level clears within $q$ steps.

Replace each multigraph vertex by $K_{2q}$, attaching its incident
edges to distinct ports. Give clique edges priority over external
edges and order each clique by $q$ disjoint Hamiltonian paths. On
$\mathbb Z_{2q}$ the paths, for $0\le i<q$, are
\[
 i,\ i-1,\ i+1,\ i-2,\ i+2,\ \ldots,\ i-(q-1),\ i+(q-1),\ i-q .
\]
The endpoint sums alternate between $2i-1$ and $2i$ modulo $2q$,
so these paths partition the edges. After $s$ simulated steps
the next path in each clique has load $\lfloor s/q\rfloor$.
It is chosen before any external edge by the minimum-load bound.
Thus the cliques connect first and the entire external process
is simulated. Splitting a clique costs at least $2q-1>3p$.
The unique minimum cut has size $3p$ and the first $hp$ trees miss
it. Since $n=10h(3^{h+1}-1)/2$, the assertion follows.
\end{proof}

This is an iteration bound for the specified greedy rule. It
does not imply a depth lower bound for parallel tree construction
or for the randomized sampling procedure above.

\clearpage
\phantomsection

\end{document}